\documentclass[a4paper,11pt]{article}
\pdfoutput=1 % if you are submitting a pdflatex (i.e., if you have
\usepackage{jheppub}
\usepackage{color} 
\usepackage{float}
\usepackage{slashed}
\usepackage{dsfont}
\usepackage{mathrsfs}
\usepackage{amsmath, amssymb, bbm}
\usepackage{subcaption}
\usepackage{booktabs}
\usepackage{physics}
\usepackage{graphicx}
\usepackage{multirow}
\usepackage{adjustbox}

\usepackage{todonotes}
\usepackage{comment}
\usepackage{enumitem}
\usepackage{pifont}  
\usepackage[all]{xy}

\begin{document}
	
	\title{\boldmath \texorpdfstring{$\mathbb Z_n$}{Zn}-symmetric deformations of circular Wilson loops in  \texorpdfstring{${\cal N}=4$}{N=4} Super Yang-Mills }
	
	\author[]{Thales Azevedo,}
	\author[]{Alfonso Ballon-Bayona}
	\author[]{and Leonardo Pazito}
	\affiliation[]{Instituto de F\'{i}sica, Universidade
		Federal do Rio de Janeiro, \\
		Caixa Postal 68528, RJ 21941-972, Brazil.}        
	\emailAdd{thales@if.ufrj.br}
	\emailAdd{aballonb@if.ufrj.br}
	\emailAdd{lmpazito@pos.if.ufrj.br}

	\abstract{ We study the vacuum expectation value $\langle\mathcal W\rangle$ of Maldacena--Wilson loops in planar $\mathcal N  = 4$ super Yang--Mills theory for a class of deformations of the circular contour invariant under discrete rotations by $2\pi/n$. At weak coupling, the one-loop contribution is computed using dimensional regularization. At strong coupling, the AdS/CFT correspondence maps the problem onto the regularized area of the minimal surface, given by an open string worldsheet in AdS space ending on the contour. We develop a method for solving the Euler--Lagrange equation of the Nambu--Goto action perturbatively in the deformation parameter. The structure of the inhomogeneous terms of the perturbative equations leads to an algorithm  that reduces the differential equations at each order to a finite set of linear algebraic systems. At leading order in both weak and strong coupling, the expansion of $\ln\langle\mathcal W\rangle$ through fourth order in the deformation parameter is proportional to the Bremsstrahlung function, with the same coefficients in both regimes except for a single quartic one, whose difference between the two regimes indicates coupling dependence beyond the Bremsstrahlung function. }
	
	\maketitle
	
	\flushbottom
	
	\section{Introduction}

	% =============================Introduction ===============
	
	% ========== Importance of Wilson Loops -- Gauge theory ==========
	Wilson loops are among the most fundamental nonlocal observables in gauge theories. They encode the holonomy of the gauge connection along closed contours, and their vacuum expectation values are central to the study of confinement and the lattice formulation of gauge theory \cite{Wilson:1974sk}. Beyond quantum field theory, these operators connect to mathematics through their relation to knot invariants and topological quantum field theory \cite{Witten:1988hf}.
	
	% ========== Supersymmetrical Wilson loops and N=4 SYM (AdS/CFT)--------
	% - Rv1
	
	In $\mathcal{N}=4$ super Yang--Mills (SYM) theory, Wilson loops admit a supersymmetric extension that couples the contour to the six adjoint scalars \cite{Maldacena:1998im, Rey:1998ik}. These Maldacena--Wilson loops are dual to fundamental strings in AdS$_5\times $S$^5$, and at strong coupling their vacuum expectation values (VEVs) are determined by the regularized area of a classical string worldsheet ending on the contour at the AdS boundary. The 1/2-BPS circular loop occupies a special place among them, since its VEV is known exactly through localization \cite{Erickson:2000af, Drukker:2000rr, Pestun:2007rz} and provides quantitative tests of the AdS/CFT correspondence. Loops that preserve fewer supersymmetries were constructed and studied in \cite{Zarembo:2002an, Drukker:2007dw, Drukker:2007qr}, and non-supersymmetric generalizations were considered in \cite{Beccaria:2018ocq}. In Minkowski signature, light-like polygonal Wilson loops are of particular interest due to their duality with scattering amplitudes \cite{Kruczenski:2002fb, Alday:2007hr, Alday:2007he, Alday:2009yn}.
	
	% ========== Small deformations and B(\lambda) =========
	Small deformations of the 1/2-BPS circle enable one to move away from the supersymmetric configuration while keeping the problem analytically tractable. Transverse deformations of the contour are generated by the displacement operator of the defect conformal field theory on the 1/2-BPS loop~\cite{Cooke:2017qgm, Giombi:2017cqn, Liendo:2018ukf}. The normalization of its two-point function is set by the Bremsstrahlung function $B(\lambda)$, which also governs the energy radiated by an accelerated quark and the small-angle limit of the cusp anomalous dimension, and  is known exactly through its relation to the circular loop~\cite{Correa:2012at, Fiol:2012sg}.
	When representing $\ln\langle\mathcal W\rangle$ as a power series in the deformation parameter---where $\langle\mathcal W\rangle$ denotes the VEV of the (Maldacena--)Wilson loop---, the quadratic term is therefore fixed by $B(\lambda)$ at any coupling. This was verified in particular at  weak and strong coupling for the wavy line in~\cite{Semenoff:2004qr}.
	Beyond quadratic order, the expansion depends on integrated correlators of additional insertions, including the four-point function of the displacement operator~\cite{Cooke:2017qgm, Giombi:2017cqn}, which are not fixed by $B(\lambda)$. 
	Whether $B(\lambda)$ remains an overall factor at higher orders of the deformation parameter is one of the questions addressed in this paper.

	% ========== Pohmeryer reduction: minimal surfaces ---- Different approach ------
	Although the AdS/CFT correspondence reduces strong-coupling computations to minimal surface problems, determining worldsheets for generic contours remains nontrivial. For a planar contour the surface lies in $\mathrm{AdS}_3$, where the Pohlmeyer reduction of the bosonic sigma model \cite{Ishizeki:2011bf, Kruczenski:2013bsa, Kruczenski:2014bla} determines both the minimal surface and its regularized area once the contour is cast in a suitable conformal parametrization. Integrability~\cite{Drukker:2005cu, Klose:2016uur, Klose:2016qfv} further implies a one-parameter spectral deformation of the contour that leaves the regularized area (and thus the VEV of the Wilson loop) invariant~\cite{Ishizeki:2011bf, Kruczenski:2014bla, Dekel:2015bla}, a symmetry that holds only approximately at weak coupling, failing  at sextic order in the deformation~\cite{Dekel:2015bla, Cooke:2018obg}. The required parametrization is known only perturbatively around the circle \cite{Dekel:2015bla} or numerically \cite{Huang:2016atz, He:2017zsk}. Independent numerical approaches have also been developed to construct minimal surfaces in $\mathrm{AdS}_3$ directly \cite{Fonda:2014cca, Katsinis:2019lrh}.

	% ========== Extension of Thale's work (minimal surfaces at strong limit) ---------
	% - Rv1
	
	Alternatively, the Euler--Lagrange equation of the Nambu--Goto action can be solved directly without the conformal parametrization. For planar deformations of the circle, this was done in \cite{Itoyama:2008je, Galakhov:2008ax} (see also
	\cite{Morozov:2008te}), in the context of the Alday--Maldacena duality \cite{Alday:2007hr, Drummond:2007aua, Brandhuber:2007yx}, by describing the contour through a Riemann map of the unit disk and
	inverting the minimal-surface operator linearized about the hemisphere order by order. 	In \cite{Azevedo:2025jra}, we developed a different implementation for elliptical deformations, in which the surface is described directly in terms of
	the polar profile of the contour, so that no Riemann map needs to be	constructed. Expanding perturbatively in the deformation parameter and
	decomposing the contour into Fourier modes reduces the nonlinear minimal-surface equation, order by order, to linear ordinary differential equations. At each	order, the inhomogeneous terms depend on the lower-order solutions, and they were found to satisfy a
	systematic pattern. Identifying this
	structure could in principle simplify the solution procedure, but	\cite{Azevedo:2025jra} left this unexplored, and it was not clear whether the
	pattern is specific to the elliptical contour or extends to other boundary
	shapes.
	
	% ========== objective of the paper -------------
	% Rv1
	In this paper, we extend the analysis of \cite{Azevedo:2025jra} to a class of planar deformations invariant under a discrete rotation by $2\pi/n$, described by the cyclic group $\mathbb{Z}_n$. The elliptical deformation corresponds to the particular case $n=2$. At weak coupling, the one-loop contribution reduces to a finite set of trigonometric integrals evaluated in closed form via dimensional regularization. At strong coupling, the general structure of the perturbative inhomogeneous terms turns the minimal surface equation at each order in the deformation parameter $\epsilon$ into a finite linear system, thereby enabling an algorithm to compute the regularized area associated with these contours. Both computations are carried out through $\mathcal O (\epsilon^4)$ for arbitrary $n$, with the strong-coupling dependence on $n$ reconstructed by rational interpolation. In both regimes, the leading-order result for $\ln(\langle\mathcal W\rangle/\langle\mathcal W_{\mathrm{circle}}\rangle)$ is proportional to $B(\lambda)$, with coefficients that coincide except for a single quartic coefficient $\kappa_n$, which takes different values at weak and strong coupling.

	% ========== Outline (Two or three paragraphs)===================

	The remainder of this paper is organized as follows. In Section~\ref{sec:General_setup} we review the weak-coupling and holographic descriptions of Maldacena--Wilson loops, summarize the known results for the circular contour, and introduce the class of $\mathbb{Z}_n$-symmetric deformations considered throughout this work. Section~\ref{sec:Weak} presents the computation of the one-loop contribution through $\mathcal{O}(\epsilon^4)$. Section~\ref{sec:Strong} constructs the perturbative minimal surfaces, shows how the structure of the source terms reduces the minimal surface equation to a finite linear algebraic system at each order, and derives the regularized area through $\mathcal{O}(\epsilon^4)$ as a function of $n$. In Section~\ref{sec:Applications} we apply the formalism to hypocycloidal and symmetric wavy deformations. Section~\ref{Sec:Discussion} combines the two regimes in terms of $B(\lambda)$ and discusses open questions. Appendix~\ref{app:Integrals} evaluates the trigonometric integrals of the weak-coupling computation, while Appendix~\ref{app:Algebric_system} constructs the algebraic system explicitly for the ellipse.
	
	\section{Maldacena--Wilson loops and \texorpdfstring{$\mathbb{Z}_n$}{Zn}-symmetric deformations of the circle}
	\label{sec:General_setup}
	
	\subsection{Definition and conventions}

	%============================================================
	% Wilson loop in N = 4
	In the context of $\mathcal{N}=4$ super Yang--Mills  (SYM), the supersymmetric (Maldacena--)Wilson loop is defined by   coupling   the gauge connection $\mathcal{A}_\mu$ ($\mu =0$ to 3) and the six adjoint scalars $\phi^i$ ($i=1$ to 6) to a closed contour $\mathcal{C} \subset \mathbb{R}^4$ parametrized by $x^\mu(\tau)$ as \cite{Maldacena:1998im,Rey:1998ik}
	\begin{equation}
		\label{eq:Euclidean_Wilson_loops}
		\mathcal{W}(\mathcal{C}) = \frac{1}{N} \mathrm{tr} \left\{ \mathcal{P} \exp \oint_{\mathcal{C}} \dd\tau \left[ i\mathcal{A}_\mu(x) \dot{x}^\mu(\tau) + \phi_i(x) |\dot{\boldsymbol{x}}(\tau)| \Theta^i(\tau) \right] \right\},
	\end{equation}
	where $ |\dot{\boldsymbol{x}}(\tau)| \equiv \sqrt{ \dot x^{\mu} (\tau) \dot x_{\mu}(\tau)}$ and $\Theta^i(\tau)$ is a unit vector in $\mathbb{R}^6$ that defines a curve on a five-dimensional unit sphere $S^5$. Different choices of $\Theta$ correspond to Wilson loops with distinct BPS properties \cite{Zarembo:2002an,Drukker:2007dw,Drukker:2007qr}. In this paper, we adopt a constant coupling $\Theta$ as in \cite{Erickson:2000af}, which yields 1/2 BPS for straight lines and circular contours and admits a simple holographic description in terms of minimal surfaces at strong coupling.

	%% ===========================================================
	% Weak coupling
	\subsubsection*{Weak coupling}
	
	% =================================================
	In the planar limit with $\lambda$ (the 't Hooft coupling) small, the VEV of~\eqref{eq:Euclidean_Wilson_loops} admits the expansion 
	\begin{equation}
		\langle	\mathcal{W}(\mathcal{C}) \rangle = 1 + \lambda \mathcal{W}_1(\mathcal{C}) + \lambda^2 \mathcal{W}_2(\mathcal{C}) + \mathcal{O}(\lambda^3).
	\end{equation}
	Regularization by dimensional reduction was employed in~\cite{Erickson:2000af} to compute the VEV of the 1/2-BPS circular Wilson loop up to two loops. A similar scheme is adopted here to evaluate the one-loop contribution $\mathcal{W}_1(\mathcal{C})$ for the deformed contours considered in this work. In this scheme, the dimension 4 is replaced by  $d  =4 - 2 \eta$, and  the gauge-field and scalar propagators have a common factor, 
	\begin{equation}
		\frac{\Gamma(1- \eta)}{4\pi^{2 -\eta}}\frac{1}{|x|^{2- 2 \eta  }}.
	\end{equation}
	With $x_i^\mu\equiv x^\mu(\tau_i)$, $\dot{x}^\mu_i \equiv \dot{x}^\mu(\tau_i)$ and $x^2_{ij}\equiv |x_i - x_j|^2$, the order-$\lambda$ contribution reads

	\begin{equation}
		\label{eq:One-loop_w}
		\mathcal{W}_1 (\mathcal{C}) = \frac{\Gamma(1 - \eta)}{16\pi^{2 - \eta}}\oint_\mathcal{C} d\tau_1 d\tau_2 \;
		\frac{|\dot{x}_1||\dot{x}_2| - \dot{x}_1 \cdot \dot{x}_2}{(x_{12}^2)^{1 - \eta}}.
	\end{equation}

	%% ===========================================================
	% Holographic description
	\subsubsection*{Holographic description}
	
	% -------- Minimal surface and Nambu - Goto action -------
	In the AdS$_5$/CFT$_4$ correspondence, the VEV of the Wilson loop is determined by the semi-classical string partition function in $\mathrm{AdS}_5 \times S^5$. In Euclidean signature, the calculation in the strong-coupling regime reduces to finding the minimal area of a fundamental string worldsheet $\Sigma_2$ anchored to the contour $\mathcal{C}$ at the AdS boundary \cite{Maldacena:1998im, Rey:1998ik}. Assuming a static configuration along $S^5$, the problem is equivalent to minimizing the Nambu--Goto action,
	\begin{equation}
		\label{eq:Nambu_Goto_Action}
		S_{\mathrm{NG}}[\Sigma_2] = \frac{1}{2\pi \alpha'} \int_{\Sigma_2} d^2\sigma \, \sqrt{\mathrm{\det} \left( G_{MN} \, \partial_\alpha X^M \, \partial_\beta X^N \right)},
	\end{equation}
	in Euclidean $\mathrm{AdS}_5$ ($\mathrm{EAdS}_5$), where $G_{MN}$ is the bulk metric, with target space indices $M,N = 0,\ldots,4$. Here, $\alpha'$ is the Regge slope parameter and $\alpha, \beta = 0,1$ label the worldsheet coordinates. The fields $X^M(\sigma^0, \sigma^1)$ describe the embedding of the worldsheet into the target space.
	
	%% ----------- Cylindrical coordinates ------------------
	For a contour lying in a two-dimensional plane of the EAdS$_5$ boundary, the minimal surface problem can effectively be reduced to the EAdS$_3$ space. In this case, it is convenient to employ the cylindrical Poincaré coordinates ($\rho, \varphi, Z$) with the metric given by
	\begin{equation}
		\label{eq:AdS_3 metric}
		\dd s^2 = \frac{L^2}{Z^2}(\dd \rho ^2 + \rho^2 \dd \varphi^2 + \dd Z^2),
	\end{equation}
	where $\rho \in [0, \infty)$, $\varphi \in [0, 2\pi)$ and $Z\in (0, \infty)$,   $L$ is the radius of EAdS$_3$ related to $\lambda$ through $L^2 = \sqrt{\lambda}\alpha^\prime$, and the conformal boundary is located at $Z = 0$. A general worldsheet embedding may be parametrized as
	\begin{subequations}
		\label{eq:General_parametrization}
		\begin{align}
			\rho & = \rho(z, \theta),\\
			\varphi&  = \varphi(z, \theta),\\
			Z & = z,
		\end{align}
	\end{subequations}
	where $\theta$ and $z$ are the worldsheet coordinates. 
	
	%% ----------- Regularized area -------------------------
	The Nambu--Goto action \eqref{eq:Nambu_Goto_Action} diverges because of the boundary singularity of the EAdS metric. This divergence reflects the infinite self-energy of an infinitely heavy probe particle in gauge theory \cite{Maldacena:1998im}. To extract a finite result, the action is regularized by a cutoff at $Z = \xi > 0$, and the divergent contribution is subtracted. As shown in  \cite{Drukker:1999zq}, this procedure is equivalently implemented via an appropriate Legendre transform of the action, yielding the following expression for the VEV of the Wilson loop,
	\begin{align}
		\label{eq:Regularized_Wilson_loop_explicitly}
		\langle{\mathcal{W}(\mathcal{C})}\rangle  =  \exp\left(-\frac{\sqrt{\lambda}}{2\pi} \tilde{A}(\Sigma_2)\right) \equiv \exp\left( -\frac{\sqrt{\lambda}}{2\pi} \left( A_\xi(\Sigma_2) - \frac{\mathscr{L}(\mathcal{C})}{\xi} \right)\right),
	\end{align}
	where 
	\begin{equation}
		\label{eq:Area_in_cylindrical_coordinates}
		A_\xi(\Sigma_2) = \int _{z>\xi}\frac{1}{z^2} \sqrt{\rho^2  \dot{\varphi}^2(1 + \rho^{\prime 2}) + \dot{\rho}^2 (1 + \rho^2  \varphi^{\prime 2}) - 2\rho^2 \dot{\rho}\dot{\varphi} \rho^\prime \varphi ^\prime } \dd \theta \dd z,
	\end{equation}
	is the area functional evaluated on the worldsheet $\Sigma_2$ that minimizes $S_{\mathrm{NG}}$ with cutoff $\xi$, and $\mathscr{L}(\mathcal{C})$ is the boundary contour length (we define $\dot{\phantom{\rho}} \equiv \partial_\theta$ and $\phantom{\rho}^\prime \equiv \partial_z $).

	%% ===========================================================
	% Circular Wilson loop and its deformations
	\subsubsection*{The 1/2-BPS circular loop}
	
	%% ==========================================================
	% Exact value for circle
	The 1/2 BPS circle is a case in which the VEV can be computed exactly. Indeed, through supersymmetric localization, the path integral reduces to a Gaussian matrix model whose evaluation in the large-$N$ limit yields \cite{Erickson:2000af, Drukker:2000rr, Pestun:2007rz}
	\begin{equation}
		\label{eq:Circular_WL_exact}
		\langle \mathcal{W}(\mathrm{circle})\rangle =  \frac{2}{\sqrt{\lambda}}I_1(\sqrt{\lambda}) = \left\{\begin{array}{cc}
			1 + \frac{\lambda}{8} + \mathcal{O}(\lambda^2) + \ldots ,	&  \lambda \ll 1 \\
			\sqrt{\frac{2}{\pi}}\frac{e^{\sqrt{\lambda}}}{(\sqrt{\lambda})^{\frac{3}{2}}}\left(1 - \frac{3}{8\sqrt{\lambda}} + \ldots\right),	& \lambda \gg 1
		\end{array}\right.
	\end{equation}
	where $I_\nu$ denotes a modified Bessel function of order $\nu$.
	
	The minimal surface associated with a unit-radius circular Wilson loop in Euclidean AdS is the hemisphere parametrized as~\cite{Berenstein:1998ij, Drukker:1999zq} (for a brief review of the solution using dilation symmetry, see also the appendix A of~\cite{Azevedo:2025jra})
	\begin{equation}
		\label{eq:Rho_circle}
		\rho_{\text{circle}}(z, \theta)  = \sqrt{1 - z^2},
	\end{equation}
	with the regularized area given by
	\begin{equation}
		\tilde{A}(\text{circle}) = -2\pi.
	\end{equation}
	%
	%% ------------ Minimal area vs exact result ---------
	In the strong-coupling regime, the minimal-area computation correctly produces  the leading-order, exponential behavior of the exact result, $\langle \mathcal{W}(\mathrm{circle})\rangle  \sim  e^{\sqrt{\lambda}}$ \cite{Drukker:1999zq}. The correcting factor  $\sim \lambda^{-3/4}$ requires the computation of the one-loop determinant of the string fluctuations around the minimal surface \cite{Drukker:2000ep, Kruczenski:2008zk, Forini:2017whz, Medina-Rincon:2018wjs}, which will not be addressed in this work. Since the leading behavior of $\ln \langle \mathcal{W}\rangle$ is unaffected by this prefactor, the minimal-area calculation can be used to analyze the leading behavior of quantities constructed from this result, such as the Bremsstrahlung function.
	
	% ========== Bremsstrahlung function and Circular Wilson loop ===========
	The Bremsstrahlung function is obtained from the circular loop as~\cite{Correa:2012at}
	\begin{equation}
		\label{eq:Bremsstrahlung_function}
		B(\lambda) = \frac{1}{2\pi^2} \lambda \partial_\lambda \ln \langle \mathcal{W}(\mathrm{circle})\rangle,
	\end{equation}
	and~\eqref{eq:Circular_WL_exact} gives the closed form~\cite{Correa:2012at,Fiol:2012sg}
	\begin{equation}
		\label{eq:B(lambda)_exact}
		B(\lambda) = \frac{1}{4\pi^2}\frac{\sqrt{\lambda}\,I_2(\sqrt{\lambda})}{I_1(\sqrt{\lambda})} = \left\{\begin{array}{cc}
			\frac{\lambda}{16\pi^2} -\frac{\lambda^2}{384\pi^2} + \mathcal{O}(\lambda^3),& \quad \lambda \ll 1 , \\
			\frac{\sqrt{\lambda}}{4\pi^2} - \frac{3}{8\pi^2} + \mathcal{O}(\lambda^{-1/2}),	& \quad  \lambda \gg 1.
		\end{array}\right.
	\end{equation}

	\subsection{\texorpdfstring{$\mathbb{Z}_n$}{Zn}-symmetric contours}
	\label{sec:Contours}

	%% ===================================================
	
	% ------------ The centered contour and the restriction ----
	Among all possible deformations of the circle, the analysis here focuses on those characterized by two parameters: $\epsilon$, controlling the amplitude of the deformation, and $n$, specifying its angular mode number. The simplest contours of this type are planar curves invariant under the $\mathbb{Z}_n$ group of rotations by $2\pi/n$ about the $Z$-axis, with $n\ge2$. Within this class, the discussion is restricted to deformations of the unit circle which can be written as
	\begin{align}
		\label{eq:N_mode_rho_y_equal_0}
		\rho(\theta) = 1 + \sum_{k=1}^\infty \epsilon^k \sum_{p=0}^k d_{k,p} \cos( n p\, \theta)\,,
	\end{align}
	where the coefficients $d_{k,p}$ encode the shape of the contour at each perturbative order.

	% ------------------- Examples -------------------
	Using complex notation for the boundary curve in the two-dimensional plane, one can verify that several examples discussed in \cite{Dekel:2015bla, Azevedo:2025jra} are special cases of the expansion \eqref{eq:N_mode_rho_y_equal_0}. We illustrate this with three concrete examples.

	\paragraph{Ellipse.} Consider the complex parametrization
	\begin{equation}
		X (\tau) = \cos(\tau) + i \sqrt{1 - \epsilon}\sin(\tau),\qquad 0\leq \tau < 2\pi\,,
	\end{equation}
	which describes an ellipse with semi-axes $a = 1$ and $b = \sqrt{1-\epsilon}$. Here the deformation parameter $\epsilon$ is related to eccentricity $\varepsilon$ by $\epsilon = \varepsilon^2$.
	
	The corresponding radial function is obtained taking $\rho(\tau) = |X(\tau)|$. However, $\tau$ does not coincide with the polar angle. Instead, the polar angle is defined by the argument of the complex coordinate,
	\begin{equation}
		\label{eq:Polar_angle}
		\theta(\tau) = \tan^{-1}\left(\frac{\Im X(\tau)}{\Re X(\tau)}\right)  \equiv F(\tau) =  \tau + \sum_i \epsilon^i f_i(\tau),
	\end{equation}
	where $f_i$ are $2\pi$-periodic functions. Since $F(\tau)$ is a perturbative deformation of the identity, it can be inverted order by order using the formula\footnote{Equation \eqref{eq:Inverse_theta_1} is equivalent to Lagrange's inversion formula \cite{Abramow:2006hand}.} 
	\begin{equation}
		\begin{aligned}
			\label{eq:Inverse_theta_1}
			\tau(\theta) & =  \theta +  \sum_{k=1}\frac{1}{k!} \frac{\dd^{k-1}}{\dd \chi^{k-1}}\left({\chi - F(\chi)}\right)^k\Big |_{\chi = \theta}\\
			& = \theta  - \epsilon f_1 (\theta) + \epsilon^2 \big(f_1(\theta)f_1^\prime(\theta) - f_2(\theta)\big)  + \mathcal{O}(\epsilon^3).
		\end{aligned}
	\end{equation}
	Substituting the inverse $\tau (\theta)$ into the radial function and expanding in $\epsilon$, one obtains     
	\begin{equation}
		\label{eq:Ellipse_para}
		\rho_{\text{ell}}(\theta) = 1 -\frac{\epsilon}{4}\left ( {1}-  \cos  (2\theta)  \right) - \frac{\epsilon^2}{16}\left ( \frac {7} {4}-  \cos  (2\theta) - \frac {3} {4}\cos  (4\theta)  \right)   + \mathcal{O}(\epsilon^3),
	\end{equation}
	which is of the form~\eqref{eq:N_mode_rho_y_equal_0} with $n=2$ and reproduces the expansion already used in~\cite{Azevedo:2025jra}. 
	
\begin{figure}[htbp]
		\centering
		\begin{subfigure}{0.24\textwidth}
			\centering
			\includegraphics[width=\textwidth]{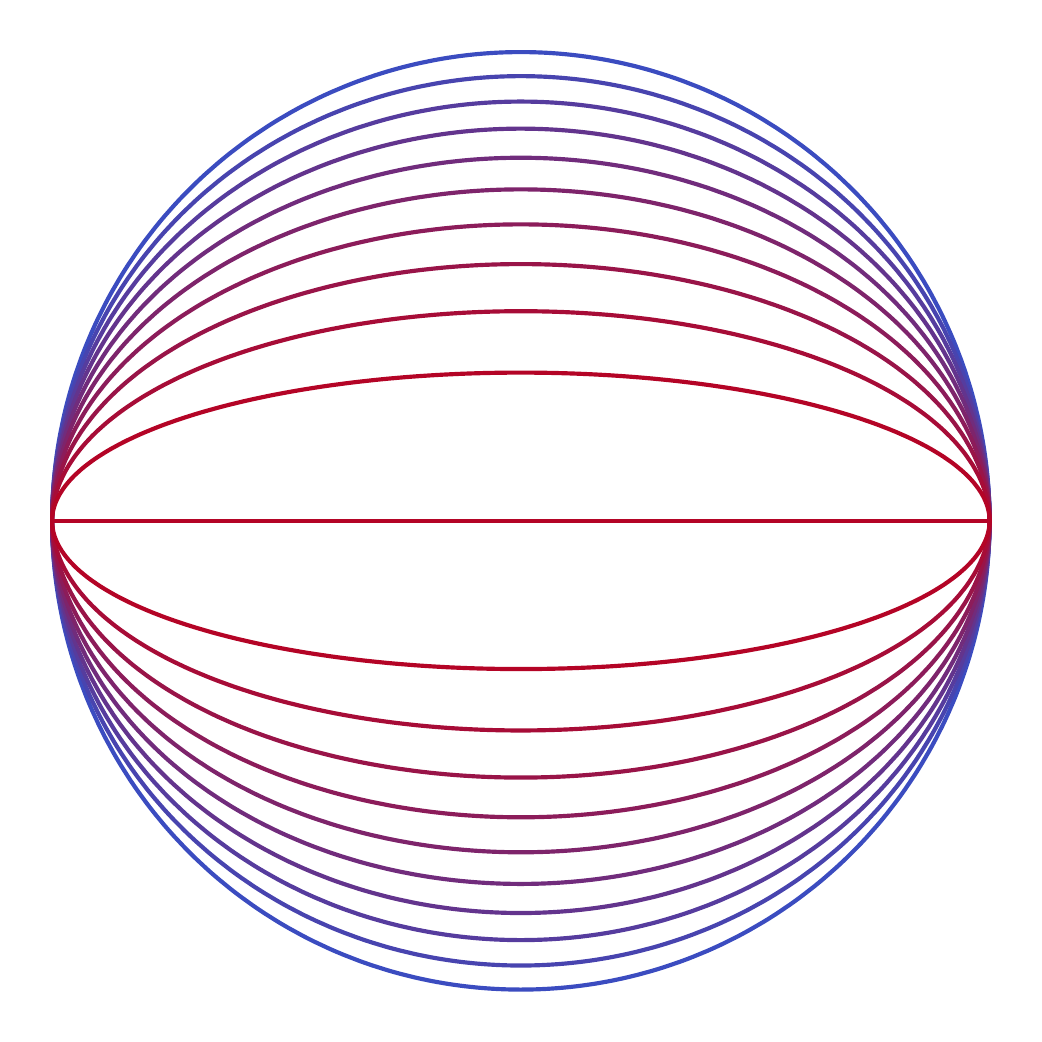}
			\caption{}
			\label{subfig:ell2}
		\end{subfigure}%
		\hfill
		\begin{subfigure}{0.24\textwidth}
			\centering
			\includegraphics[width=\textwidth]{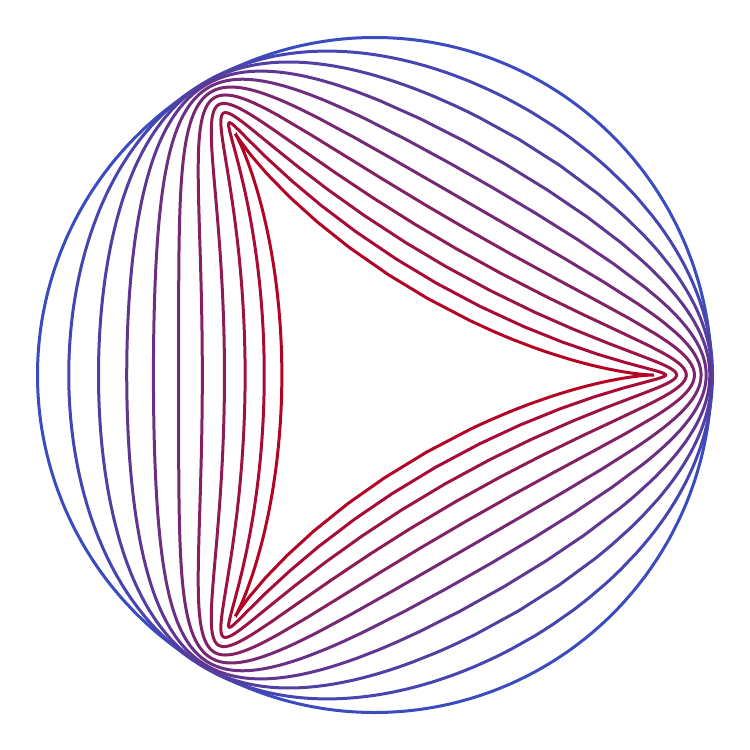}
			\caption{}
			\label{subfig:hyp3}
		\end{subfigure}%
		\hfill
		\begin{subfigure}{0.24\textwidth}
			\centering
			\includegraphics[width=\textwidth]{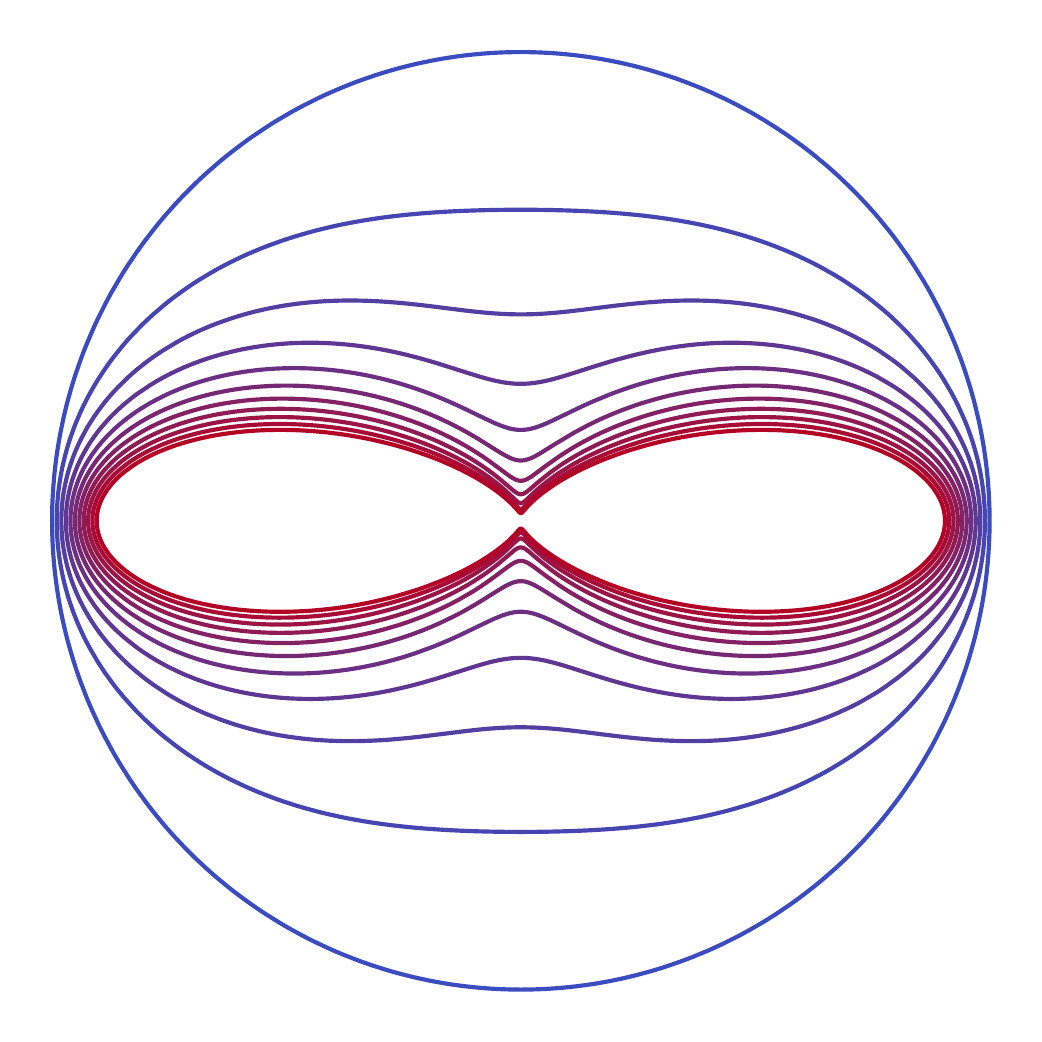}
			\caption{}
			\label{subfig:sym2}
		\end{subfigure}%
		\hfill
		\begin{subfigure}{0.24\textwidth}
			\centering
			\includegraphics[width=\textwidth]{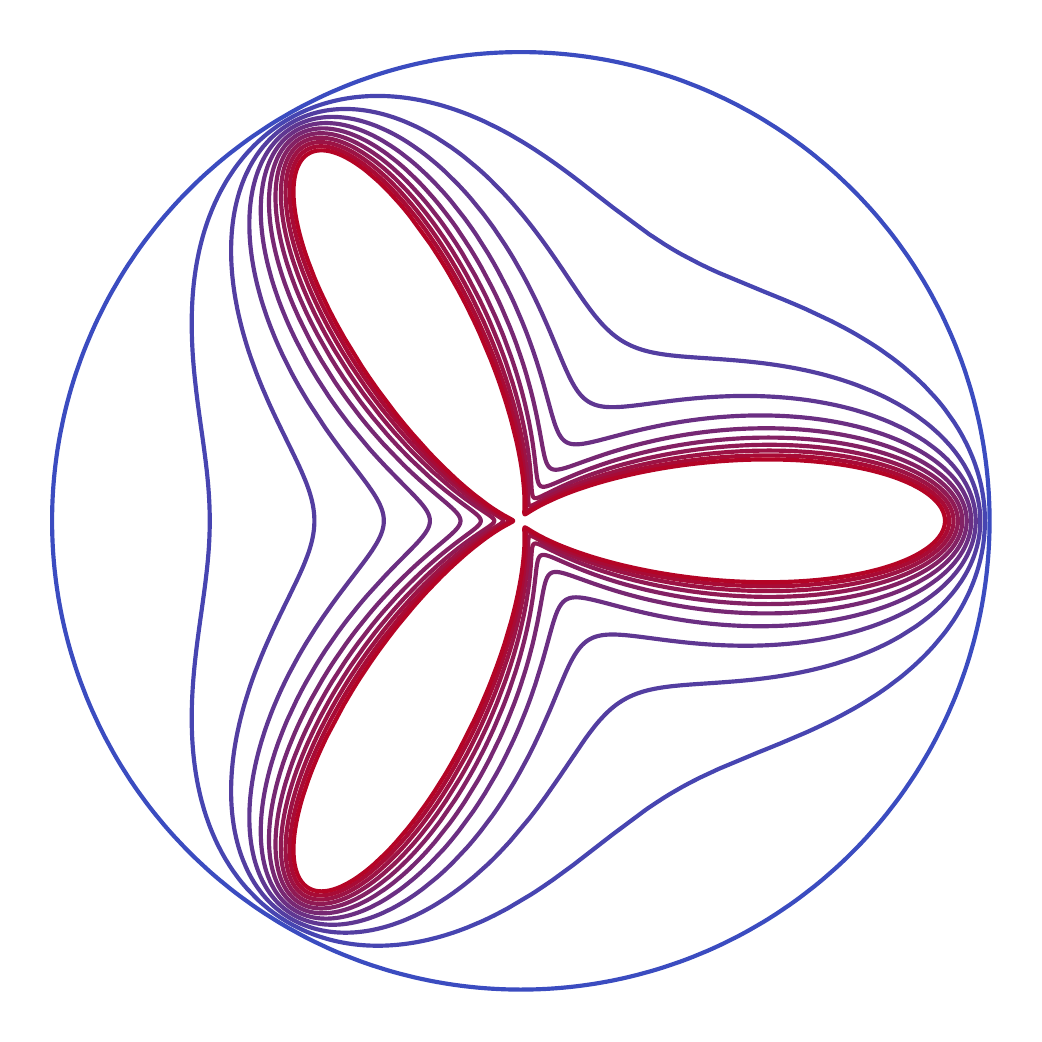}
			\caption{}
			\label{subfig:sym3}
		\end{subfigure}
		\caption{Circular deformations in the boundary plane for different values of the deformation parameter $\epsilon$, shown for the hypocycloidal family with $n=2$ (the elliptical case, panel~\ref{subfig:ell2}) and $n=3$ (panel~\ref{subfig:hyp3}), and for the symmetric wavy family with $n=2$ (panel~\ref{subfig:sym2}) and $n=3$ (panel~\ref{subfig:sym3}). The contours are scaled for better visualization.}
		\label{fig:contours}
	\end{figure}

	\paragraph{Hypocycloid.}The complex parametrization of the deformation from a circle to a hypocycloid (see Fig.~\ref{fig:contours}) is given by
	\begin{equation}
		\label{eq:Hypo_para}
		X(\tau) = e^{i \tau} + \frac{\epsilon}{n-1} e^{-i(n-1) \tau}, \qquad 0\leq \tau < 2\pi\,.
	\end{equation}
	This deformation generalizes the elliptical case~\eqref{eq:Ellipse_para} to $n>2$, since setting $n=2$ yields an ellipse with semi-axes $a = 1 + \epsilon$ and $b = 1 - \epsilon$.\footnote{ Note that the deformation parameter differs from that of~\eqref{eq:Ellipse_para} and is related to the eccentricity by $\epsilon_{\mathrm{ecc}}^2 = 4\epsilon/(1+\epsilon)^2$.}
	Following the perturbative inversion procedure discussed in the elliptical case, one obtains the expansion of the radial function in terms of the polar angle,
	\begin{equation}
		\label{eq:Hypo_n}
		\begin{aligned}
			\rho_{\text{hypo}}(\theta) & =  1 + \frac{1}{n-1}\cos(n \theta)\epsilon + \frac{(1-2n)\epsilon^2}{4(n-1)^2}\left(1 - \cos(2 n \theta)\right)   \\&  + \frac{(1-3n)\epsilon^3}{8(n-1)^2}(\cos(n \theta) - \cos(3 n \theta))  + \mathcal{O}(\epsilon^4).
		\end{aligned}
	\end{equation}
	\paragraph{Symmetric wavy circle.} The complex parametrization in this case is given by
	\begin{equation}
		\label{eq:wavy_para}
		X(\tau) = e^{i \tau  + \epsilon \cos(n \tau)}, \qquad 0\leq \tau < 2\pi\,.
	\end{equation}
	In this case, the polar angle is trivial and no inversion is required.  The radial function is known in closed form,
	\begin{align}
		\rho_{\mathrm{sym}}(\theta) & = e^{\epsilon \cos (n \theta)} =  1 + \cos (n\theta)\epsilon + \frac{1}{4}(1 + \cos(2n \theta))\epsilon^2 + \frac{1}{24}(3 \cos (n \theta) + \cos(3 n \theta)) \epsilon^3  \nonumber\\
		\label{eq:Symwavys}
		& + \frac{1}{192}(3 + 4 \cos(2n \theta) + \cos(4n \theta))\epsilon^4 + \mathcal{O}(\epsilon^5).
	\end{align}
	
	%

	% ============== Figures ==============================

	% ==============================================
	\section{Weak coupling: one-loop computation}
	\label{sec:Weak}

	This section presents a method to compute the order-$\lambda$ contribution given in~\eqref{eq:One-loop_w} for the contours~\eqref{eq:N_mode_rho_y_equal_0}. To write the general expression of the integrand, consider the Cartesian parametrization
	\begin{equation}
		\begin{aligned}
			x^1(\tau)  = \rho(\tau) \cos(\tau) , \quad & \quad 
			x^2(\tau)  = \rho(\tau) \sin(\tau) \, , \\
			\quad	\quad x^3(\tau)   = \, &x^4 (\tau) = 0 \, ,  \label{eq:Cartesian_para}
		\end{aligned}
	\end{equation}
	as well as the radial and angular unit vectors of the polar frame, $\hat{e}_\rho(\tau) = (\cos(\tau), \, \sin(\tau))$ and $\hat{e}_\theta (\tau) = (-\sin(\tau), \cos(\tau))$. Differentiating $x(\tau)$ with respect to $\tau$ yields
	\begin{equation}
		(\dot x^1, \dot x^2) = \dot{\rho}(\tau)\hat{e}_\rho(\tau) + \rho(\tau) \hat{e}_{\theta}(\tau).
	\end{equation}
	
	Given the identities 
	\begin{align}
		\hat{e}_\rho(\tau_1)\cdot \hat{e}_\rho(\tau_2) &= \hat{e}_\theta(\tau_1)\cdot \hat{e}_\theta(\tau_2)  = \cos(\tau_{12}),\\
		\hat{e}_\rho(\tau_1) \cdot \hat{e}_\theta(\tau_2) &= -\hat{e}_\theta(\tau_1) \cdot \hat{e}_\rho(\tau_2)  = \sin(\tau_{12}),
	\end{align}
	where $\tau_{12}\equiv \tau_1 - \tau_2$, and writing $\rho_i \equiv \rho(\tau_i)$, the coefficient of the one-loop contribution becomes  
	\begin{equation}
		\label{eq:W_1_general}
		\mathcal{W}_1(\mathcal{C}) = \frac{\Gamma(1-\eta)}{16 \pi^{2-\eta}}
		\oint_{\mathcal{C}} \dd\tau_1 \dd\tau_2\,
		\frac{N_{12}}{\big(\rho_1^2 + \rho_2^2
			- 2\rho_1\rho_2\cos\tau_{12}\big)^{1-\eta}},
	\end{equation}
	where
	\begin{equation}
		N_{12} = \sqrt{(\rho_1^2+\dot\rho_1^{2})(\rho_2^2+\dot\rho_2^{2})}
		- (\dot\rho_1\dot\rho_2+\rho_1\rho_2)\cos\tau_{12}
		- (\dot\rho_1\rho_2-\rho_1\dot\rho_2)\sin\tau_{12} .
	\end{equation}
	Its expansion about $\epsilon = 0$ is written as
	\begin{equation}
		\label{eq:W_1_expansion}
		\mathcal{W}_1(\mathcal{C}) = \sum_{k=0}\epsilon^k \mathcal{W}_1^{(k)}(\mathcal{C})\quad \mathrm{with}\quad\, 	\mathcal{W}_1^{(k)}(\mathcal{C}) = \frac{1}{k!}\left.\frac{\partial^k\mathcal{W}_1(\mathcal{C})}{\partial \epsilon^k}\right|_{\epsilon = 0}.
	\end{equation}
	
	It is convenient to define the new variables $u = (\tau_1 - \tau_2)/2$ and $v = (\tau_1 + \tau_2)/2$, for which $\dd\tau_1\, \dd\tau_2 = 2\, \dd u\, \dd v$. The square $[0, 2\pi]\times [0, 2\pi]$ maps to the region
	\begin{align}
		u &\le v  \le  2\pi  + u ,	\qquad -u  \le v \le 2\pi - u,\nonumber
	\end{align}
	or, equivalently, $v \in [|u|, 2\pi - |u|]$ with $u\in[-\pi,\pi]$. In terms of these variables, each coefficient $\mathcal{W}_1^{(k)}(\mathcal{C})$  is given by a linear combination of the integrals
	\begin{subequations}
		\label{eq:Master_integrals}
		\begin{align}
			\label{eq:I_0_expression}
			\mathcal{I}_{\alpha}&= \int_{-\pi}^{\pi} \dd u \int_{|u|}^{2\pi - |u|}\dd v\sin^\alpha (u),\\
			\label{eq:J_alpha_definition}
			\mathcal{J}_\alpha(m_1,m_2)& = \int_{-\pi}^{\pi} \dd u\int_{|u|}^{2\pi - |u|}\dd v \sin^{\alpha} ( u)  \sin (m_1 \,u + m_2 \, v),\\
			\label{eq:K_alpha_definition}
			\mathcal{K}_\alpha(m_1,m_2)& = \int_{-\pi}^{\pi} \dd u\int_{|u|}^{2\pi - |u|}\dd v \sin^{\alpha} ( u)  \cos (m_1 \,u + m_2 \, v),
		\end{align}
	\end{subequations}
	where $m_1, m_2 \in \mathbb{Z}$ and $\alpha = -\ell + 2 \eta$, with $\ell \in \mathbb{Z}$. These integrals are discussed in detail in Appendix~\ref{app:Integrals}.

	%\subsection{Order \texorpdfstring{$\epsilon^0$}{epsilon0}}
	
	The order $\epsilon^0$ represents the circular case. The resulting expression with   $\eta\neq0$ is obtained by taking $\rho_1 = \rho_2 = 1$ in~\eqref{eq:W_1_general}
	
	\begin{equation}
		\label{eq:W_1-0}
		\begin{aligned}
			\mathcal{W}_1^{(0)}(\mathcal{C}) & = \frac{\Gamma(1 - \eta)}{2^{4 - 2 \eta}\pi^{2 - \eta}} \mathcal{I}_{2 \eta}  = \frac{1}{8} + \mathcal{O}(\eta),
		\end{aligned}
	\end{equation}
	which is in agreement with~\eqref{eq:Circular_WL_exact}.
	
	%\subsection{Order \texorpdfstring{$\epsilon^1$}{epsilon1}}
	%\label{subsection: order1}
	The method to compute the term $\mathcal{W}_1^{(k)}(\mathcal{C})$ for $k\ge 1$ is the same. First, take the $k-$th derivative with respect to $\epsilon$ as described in~\eqref{eq:W_1_expansion}. Second, use the map $(\tau_1 , \tau_2)\to ( u + v, v-u)$. Using trigonometric identities, the integral can be written in terms of $\mathcal{I}_{\alpha}$, $\mathcal{J}_\alpha(m_1,m_2)$ and $\mathcal{K}_{\alpha}(m_1,m_2)$. Since the possible poles of these functions are simple ($\sim 1/\eta$), any $\mathcal{O}(\eta^2)$ contribution is dropped from the outset. The last step is to expand in $\eta$ and take the limit $\eta \to 0$. To illustrate, consider $k=1$. After the first and second steps, the coefficient becomes
	\begin{equation}
		\begin{aligned}
			\mathcal{W}_{1}^{(1)}(\mathcal{C})& = \frac{\eta \Gamma(1-\eta)}{2^{4 - 2 \eta}\pi^{2 - \eta}}\Big(\mathcal{I}_{ 2\eta - 2} - \mathcal{K}_{2 \eta - 2}(2, 0)\Big)d_{1,0} -\frac{d_{1,1}\Gamma(1 - \eta)}{4^{3 - \eta}\pi^{2-\eta}}\Big(( \eta - n) \big(\mathcal{K}_{2\eta - 2}(2 - n, -n)\\& +  \mathcal{K}_{2\eta - 2}(2 - n, n)\big) - 2 \eta \big(\mathcal{K}_{2\eta - 2}(-n, n) + \mathcal{K}_{2\eta - 2}(n, n)\big) + (n + \eta)\big( \mathcal{K}_{2\eta - 2}(2 + n, -n)\\& +  \mathcal{K}_{2\eta - 2}(2 + n, n)\big)\Big).
		\end{aligned}
	\end{equation}

	Every integral in the term proportional to $d_{1,1}$ has $m_2=\pm n\neq0$ and $m_1\pm m_2$ even. For such arguments, the integrand of~\eqref{eq:E_folded} in Appendix~\ref{app:Integrals} is odd under $u\to\pi-u$, so that $\mathcal K_\alpha(m_1,m_2)$ vanishes identically for every $\eta$. In the term proportional to $d_{1,0}$, the integral $\mathcal I_{2\eta-2}=-4\pi^2\eta+\mathcal O(\eta^2)$ follows from~\eqref{eq:I_expansion}, whereas $\mathcal K_{2\eta-2}(2,0)=-4\pi^2+\mathcal O(\eta)$ remains finite. Because of the overall factor $\eta$, this term is of order $\eta$, 
	\begin{equation}
		\label{eq:W_1-1}
		\mathcal{W}_{1}^{(1)}(\mathcal{C}) = \mathcal{O}(\eta).
	\end{equation}
	
	This result is expected at any coupling and reappears at strong coupling as $A^{(1)}=0$ (Section~\ref{sec:Strong}). The first-order variation of $\ln\langle\mathcal W\rangle$ is the integrated one-point function of the displacement operator on the 1/2-BPS circle, which vanishes by conformal symmetry~\cite{Cooke:2017qgm}. Therefore, the $\epsilon$-dependent part of the expansion starts at order $\epsilon^2$. Collecting the contributions that survive as $\eta\to0$, we obtain
	\begin{align}
		\mathcal W_1^{(2)}(\mathcal C) & = -4^{\eta-4}\,\pi^{\eta-2}\,\Gamma(1-\eta)\,d_{1,1}^2\Big(-(n^2+2)\,\mathcal K_{2\eta-4}(2n,0)+(n^2+1)\big(\mathcal K_{2\eta-4}(2n-2,0)\nonumber\\
		& +\mathcal K_{2\eta-4}(2n+2,0)\big)-\frac{n^2}{2}\big(\mathcal K_{2\eta-4}(2n-4,0)+\mathcal K_{2\eta-4}(2n+4,0)\big)\Big), \nonumber\\
		\label{eq:W_12_correction_weak}
		& = \frac{d_{1,1}^2}{16}n (n^2-1).
	\end{align}
	
	The algorithm described before can be implemented in \textit{Wolfram Mathematica}.  Computing the terms of the expansion~\eqref{eq:W_1_expansion} up to $k = 4$ yields
	\begin{subequations}
		\begin{align}
			\mathcal{W}_1^{(3)}(\mathcal{C})& = -\frac{n(n^2-1)}{8}d_{1,1}(d_{1,0}d_{1,1} - d_{2,1}),\\
			\mathcal{W}_1^{(4)}(\mathcal{C})& = \frac{n(n^2-1)}{16}(3d_{1,0}^2 d_{1,1}^2  + {d^2_{2,1}}- 4 d_{1,0}d_{1,1}d_{2,1} + 2 d_{1,1}d_{3,1}-2d_{1,1}^2d_{2,0}) \nonumber\\
			&\;+ \frac{n(4 n^2 -1)}{8}d_{2,2}^2-\frac{n(5n^2 - 2)}{16}d_{1,1}^2d_{2,2} - \frac{n(12 - 28n^2 + 7n^4)}{384}d_{1,1}^4.
		\end{align}
	\end{subequations}
	
	Since $\ln\langle\mathcal{W}\rangle = \lambda\mathcal{W}_1 + \mathcal{O}(\lambda^2)$, the deformation-dependent part of the Wilson loop at leading order in the weak-coupling expansion reads
	\begin{equation}
		\label{eq:lnW_weak}
		\ln\frac{\langle\mathcal{W}(\mathcal{C})\rangle}{\langle\mathcal{W}(\mathrm{circle})\rangle}
		= \lambda\left(\mathcal{W}_1(\mathcal{C}) - \mathcal{W}_1^{(0)}\right) + \mathcal{O}(\lambda^2)
		= \lambda\sum_{k=2}^{4}\epsilon^k\, \mathcal{W}_1^{(k)} + \mathcal{O}(\lambda^2,\epsilon^5).
	\end{equation}
	
	% =====================================================
	\section{Strong coupling and minimal surfaces in AdS space}
	
	\label{sec:Strong}

	Since rotations in the plane transverse to $Z$ are isometries of the EAdS metric~\eqref{eq:AdS_3 metric}, the minimal surface inherits the $\mathbb{Z}_n$ symmetry of its boundary contour. Therefore, the surface crosses the symmetry axis at a  point $Z = z_\star$, where $\rho(z_\star, \theta) = 0$ for all $\theta$, which may or may not  be the global maximum of $Z$.\footnote{The surface may instead have a local minimum at $z_\star$ and $n$ local maxima located at
		\begin{equation*}
			(Z, \rho, \varphi) = \Big(z_c,\, \rho_c,\, \theta_c + \frac{2\pi \ell}{n}\Big), \qquad \ell = 0, \ldots, n-1,
		\end{equation*}
		with $\rho_c > 0$ and $\theta_c$ constant. In this case, the embedding function $\varphi(z, \theta)$ takes only $n$ discrete values at the level $Z = z_c$, and the analysis becomes considerably more involved.} For the circle, the maximum of the hemisphere lies on the axis and is non-degenerate, which motivates the assumption, adopted throughout this work, that $Z = z_\star$ remains the unique global maximum for sufficiently small $\epsilon$.

	Since $z_\star$ is a critical point of $Z$ on the worldsheet, $\partial_z \rho$ diverges there, as in the unit circular case~\eqref{eq:Rho_circle} with $z_\star = 1$. The normalized coordinate $y = z/z_\star$ pins this singularity at $y = 1$ to all orders in $\epsilon$. Following~\cite{Azevedo:2025jra}, the maximum height is expanded as 
	\begin{equation}
		\label{eq:Z_star assumption}
		Z_{\text{max}} \equiv z_\star = 1 + \sum_{k=1}^\infty z_k \, \epsilon^k.
	\end{equation}

	\subsection{Perturbative method for the minimal surface}
	% ----------------- Euler-Lagrange equation ----------------
	Under the assumption that $z_\star$ is the global maximum, each level curve $Z = \text{const}$ of the surface winds once around the symmetry axis, so the reparametrization freedom in $\theta$ allows the choice $\varphi(z,\theta) = \theta$ in~\eqref{eq:General_parametrization}. In the worldsheet coordinates $(y,\theta)$ with $y = z/z_\star$, the unregularized area functional~\eqref{eq:Area_in_cylindrical_coordinates} reads
	\begin{equation}
		\label{eq:Nambu--Goto_action}
		A(\Sigma_2) = \int_{0}^{2\pi} \int_0^1 \frac{1}{z_\star y^2}
		\sqrt{\rho^2 \left( 1 + \frac{\rho^{\prime 2}}{z_\star^2} \right) + \dot{\rho}^2} \, \dd y \, \dd\theta \equiv \int \mathcal{L}(\rho, \rho', \dot{\rho}, y) \, \dd y \, \dd\theta\,,
	\end{equation}
	where henceforth $\rho = \rho(y, \theta)$, $\rho^\prime = \frac{\partial \rho}{\partial y}$ and $\dot \rho = \frac{\partial \rho}{\partial \theta}$. The Euler--Lagrange equation for $\rho$ yields a second-order nonlinear partial differential equation
	\begin{equation}
		\label{eq:Differential_equation_rho_y}
		\begin{split}
			0 & = \mathcal{F}[\rho] \equiv \rho^3\big(z_\star^2 y\rho'' - 2\rho'(z_\star^2+\rho'^2)\big) - 2z_\star^4 y\dot\rho^2 - z_\star^2 y\rho^2(z_\star^2+\rho'^2) \\&\quad + z_\star^2\rho\Big(y\ddot\rho(z_\star^2+\rho'^2) + \dot\rho\big(\dot\rho(y\rho''-2\rho') - 2y\rho'\dot\rho'\big)\Big).
		\end{split}
	\end{equation}

	% ----------------- surface ansatz -----------------------
	Since we aim to analyze perturbative deviations from the circular contour in powers of the deformation parameter $\epsilon$, the nonlinearity of equation~\eqref{eq:Differential_equation_rho_y} can be handled perturbatively. We therefore expand the radial function as
	\begin{equation}
		\label{eq:General_ansatz}
		\rho(y, \theta) = \rho_0(y) + \sum_{k=1}^\infty \epsilon^{k} \rho_{k}(y, \theta),
	\end{equation}
	where $\rho_0 (y) = \sqrt{1 - y^2}$ is the circular solution given in~\eqref{eq:Rho_circle}. Given the form of the boundary contour~\eqref{eq:N_mode_rho_y_equal_0}, the $k$-th order correction $\rho_k$ inherits the discrete $\mathbb Z_n$ rotational symmetry and admits the Fourier-like decomposition
	\begin{equation}
		\label{eq:General_ansatz_rho_k}
		\rho_{k}(y, \theta) = \sum_{p=0}^k \rho_{k,p}(y) \cos(n p \theta),
	\end{equation}
	with the Dirichlet boundary conditions fixed by the contour expansion~\eqref{eq:N_mode_rho_y_equal_0} and the $z_\star$-related assumption,
	\begin{equation}
		\label{eq:Boundary_conditions}
		\rho_{k,p}(0) = d_{k,p}, \quad \quad \rho_{k,p}(1) = 0.
	\end{equation}
	
	% -------- General structure of the perturbative differential equations -----------
	
	As expected in perturbation theory, the equation for $\rho_k$ is linear and sourced by lower-order solutions. Its form is obtained by expanding~\eqref{eq:Differential_equation_rho_y} and collecting terms at $\mathcal{O}(\epsilon^k)$. It was shown in~\cite{Azevedo:2025jra} that these equations take the form
	\begin{equation}
		\label{eq:General perturbative equation k}
		(\mathcal{D} + y \partial_\theta^2)\rho_{k}(y, \theta) = z_k H(y)  + S_k(y, \theta),
	\end{equation}
	where $z_k$ was defined in eq.~\eqref{eq:Z_star assumption},
	\begin{equation}
		\label{eq:Differential_operator}
		\mathcal{D } \equiv y - 2(1-y^4)\partial_y + y(1-y^2)^2 \partial_y^2,
	\end{equation}
	\begin{equation}
		H(y) = 2 y \sqrt{1- y^2}(1+y^2),
	\end{equation}
	and
	$S_k(y, \theta)$ denotes source terms which include nonlinear combinations  of $\{ \rho_j \}_{j < k}$ and admit the Fourier-like expansion
	\begin{equation}
		\label{eq:Source_terms_expansion}
		S_k(y,\theta) = \sum_{p=0}^k S_{k,p}(y) \cos(n p \theta).
	\end{equation}
	The  operator $\mathcal{D}$ follows from the linearization of $\mathcal{F}$ in \eqref{eq:Differential_equation_rho_y} about the circular solution $\rho_0(y)$. For any perturbation $\zeta(y, \theta)$,
	\begin{equation}
		\label{eq:Differential_operator_property}
		(\mathcal{D} + y \partial_\theta^2) \zeta(y, \theta)  = \rho_0(y) \left.\frac{\dd}{\dd \alpha} \mathcal{F}[\rho_0(y) + \alpha \zeta({y,\theta})]\right|_{\alpha = 0},
	\end{equation}
	where the factor $\rho_0(y)$ renders the coefficients of $\mathcal D$ polynomial in $y$. 
	
	% ----------- "homogeneous" solution --------------- 
	The expansions of $\rho_k$ and $S_k$ in~\eqref{eq:General_ansatz_rho_k} and~\eqref{eq:Source_terms_expansion} allow us to write a general equation for $\rho_{k,p}$ as
	\begin{equation}
		\label{eq:Rho_kp_differential_equation}
		(\mathcal{D}-p^2n^2y)\rho_{k, p}(y) =  z_k \delta_{p,0}H(y)+ S_{k,p}(y).
	\end{equation}
	Since the perturbative equations are linear, the solution at each order decomposes into a homogeneous contribution and a particular solution. The homogeneous part corresponds to setting the source term to zero, $S_{k,p}(y)=0$.\footnote{Strictly, retaining $H(y)$ in the $p=0$ homogeneous equation is an abuse of terminology, since $H(y)$ is not part of the source-free solution. We keep it because this term persists in the $p=0$ mode at every perturbative order  and is essential for determining $z_k$. The value of $z_k$ may nevertheless be modified by a non-vanishing source $S_{k,0}(y)$, as we shall see. } By applying the Dirichlet boundary conditions~\eqref{eq:Boundary_conditions}, the homogeneous solutions assume the following form,
	\begin{subequations}
		\label{eq:Homogeneous_solutions}
		\begin{align}
			\label{eq:Rho_k0_homogeneous}
			\rho^h_{k,0}(y) & = d_{k,0}\sqrt{1-y^2}, \quad \quad \text{with }z_{k} = d_{k,0},\\
			\label{eq:Rho_kp_homogeneous}
			\rho_{k,p}^h(y) & = d_{k,p}(1+ n p y)\frac{(1-y)^{\frac{np - 1}{2}}}{(1+y)^{\frac{np + 1}{2}}}, \quad \quad \text{for } p>0.
		\end{align}
	\end{subequations}

	The condition $z_k = d_{k,0}$ ensures regularity at $y=1$. As shown in \cite{Azevedo:2025jra}, the general solution of the $p=0$ mode contains a logarithmic contribution proportional to $\tanh^{-1}(y) \sim -\ln(1-y)$, which diverges at the tip of the surface. This term arises only for $p=0$ and plays a crucial role in determining $z_k$. The presence of the source term modifies this relation by introducing additional contributions to $z_k$ through the particular solution.
	
	\subsection{Rationalization and polynomial reduction}
	% ----------- Pattern of the source term ------------
	The first source term $S_1(y,\theta)$ obtained from the expansion of the general differential equation~\eqref{eq:Differential_equation_rho_y} vanishes. Consequently, the first-order solution is given directly by the homogeneous expression~\eqref{eq:Homogeneous_solutions}. This observation provides useful insight into the structure of the higher-order source terms appearing for $k>1$. In particular, the form of the homogeneous solution~\eqref{eq:Rho_kp_homogeneous} suggests that higher-order source terms and their corresponding solutions can be written in a rational form characterized by a factor $(1+y)^{-m_k}$, where $m_k$ is taken to be an integer determined by the highest Fourier mode $p=k$.\footnote{When the power of $(1+y)$ becomes half-integer,  it is convenient to rewrite the solution by extracting a factor of $\sqrt{1-y^2}$.  For example, Eq.~\eqref{eq:Rho_kp_homogeneous} for $p=1$ and $n$   even becomes
		\begin{equation}
			\label{eq:Normalization_of_m}
			\rho_{1,1}^h(y) = d_{1,1}(1+n y)\sqrt{1-y^2}\frac{(1-y)^{\frac{n -2}{2}}}{(1+y)^{\frac{n+2}{2}}}.
		\end{equation}\label{footnote:m_half-integer}}
	
	% ------ Notation and assumption under \rho_{k,p}-----------
	Let $m_k$ and $m_k^h$ denote the powers of the denominator $(1+y)^m$ appearing in the source term $S_k$ and the homogeneous solution $\rho_{k,k}^h$ at $\mathcal{O}(\epsilon^k)$, respectively. Expanding equation~\eqref{eq:Differential_equation_rho_y} to order $\mathcal{O}(\epsilon^2)$ reveals that $m_2 - m_2^h = 1$. Due to the nonlinear structure of the differential equation, this difference grows with increasing order. We therefore assume that the particular solution $\rho_k$ inherits the denominator structure of the source term $S_k$, as verified for the ellipse in~\cite{Azevedo:2025jra}. Specifically, a convenient ansatz for  the solutions to~\eqref{eq:General perturbative equation k} subject to the boundary conditions~\eqref{eq:Boundary_conditions} takes the form 
	\begin{subequations}
		\label{eq:Solution_ansatz}
		\begin{align}
			\rho_{k,0}(y) & = \sqrt{1-y^2}\frac{P^{n,k,0}_{m_{n,k}}(y)}{(1+y)^{m_{n,k}}},\\
			\rho_{k,p}(y) & = \sqrt{1-y^2}\frac{P_{m_{n,k} - 1}^{n,k,p}(y)}{(1+y)^{m_{n,k}}},\qquad \text{if } np \, \,\text{is even (and nonzero)},\\
			\rho_{k,p}(y) & =\frac{P_{m_{n,k}}^{n,k,p}(y)}{(1+y)^{m_{n,k}}}, \qquad \quad \qquad \,\,\,\,\text{if } np\,\,\text{is odd},
		\end{align}
	\end{subequations}
	where $P^{n,k,p}_m(y)$ is a polynomial of degree $m$,
	\begin{equation}
		\label{eq:P_polynomial}
		P^{n,k,p}_m (y) = \sum_{i=0}^m a_{i}^{n,k,p}y^i,
	\end{equation}
	and $m_{n,k}$ is an integer determined order-by-order that depends on $n$ and the order $k$. The reduction in polynomial degree for $p>0$ when $np$ is even reflects the extraction of the $\sqrt{1-y^2}$ factor, which rationalizes half-integer exponents as explained in footnote~\ref{footnote:m_half-integer}.
	Note that the ansatz in~\eqref{eq:Solution_ansatz} can be written in unified form as
	\begin{equation}
		\label{eq:Solution_form_general}
		\rho_{k, p}(y) =\Phi_{n,k,p} (y)P^{n,k,p}_{m_{n,k} + (np\,\mathrm{mod }\, 2) - 1 + \delta_{p,0}}(y), 
	\end{equation}
	where
	\begin{equation}
		\label{eq:Phi_function}
		\Phi_{n,k,p} (y) =  \frac{(1-y^2)^{\frac{1 - (np\,\mathrm{mod }\, 2)}{2}}}{(1+y)^{m_{n,k}}}.
	\end{equation}
	
	%===== Structure of S_{k,p} =============
	The parameter $m_{n,k}$ can be determined by analyzing the recursive difference $m_{n,k+1}-m_{n,k}$. This is done by computing the form of the source term $S_{k+1}(y)$ assuming the ansatz~\eqref{eq:Solution_form_general} for $\rho_{k,p}$. Despite the nonlinearity of~\eqref{eq:Differential_equation_rho_y}, after expanding in $\epsilon$ and obtaining the linearized equation~\eqref{eq:General perturbative equation k} for $\rho_{k+1}(y, \theta)$, it is possible to identify the following contribution for $S_{k+1}(y,\theta)$,
	\begin{equation}
		\label{eq:Source_term_structure}
		S_{k+1}(y, \theta) \, \sim  y (1-y^2)^{\frac{3}{2}} \rho_1(y, \theta) \partial_y^2 \rho_{k}(y, \theta).
	\end{equation}
	This term is sufficient to determine the recursion relation for $m_{n,k}$. 
	
	% ========= m recursive relation ==================
	Computing the dominant contribution from~\eqref{eq:Source_term_structure} for even and odd values of $n,\,k$ and $p$ leads to the recursion relation
	\begin{equation}
		\label{eq:Recursive_relation}
		m_{n,k+1} - m_{n,k} = \left\lfloor \frac{n}{2} \right\rfloor +1+ (nk \bmod 2).
	\end{equation}
	Solving this recursion with the initial condition $m_{n,1} = \left\lfloor \frac{n}{2} \right\rfloor +1 $ yields the closed form
	\begin{equation}
		\label{eq:M_nk}
		m_{n,k} = \left\lfloor \frac{n k}{2} \right\rfloor + k.
	\end{equation}

	% ===========Source terms - structure and F function ====================
	% 
	Furthermore, equation~\eqref{eq:Source_term_structure} also allows us to derive an expression for the numerator of $S_{k,p}(y)$, which produces  
	\begin{equation}
		\label{eq:Source_term_expression_general}
		S_{k,p}(y) = \Phi_{n,k,p} (y) Q^{n,k,p}_{m_{n,k} + (np\,\,\mathrm{mod }\, 2)}(y),
	\end{equation}
	where $Q^{n,k,p}_m(y)$ is a polynomial of degree $m$,
	\begin{equation}
		Q^{n,k,p}_m(y) = \sum_{i=0}^m b_{i}^{n,k,p}y^i.
	\end{equation}
	For notational simplicity, in what follows we suppress the indices $(n,k,p)$ on the polynomials $P$ and $Q$ and the function $\Phi$, and write $m \equiv m_{n,k}$.
	
	% ==============================================
	% ==============================================
	\subsection{Algebraic equations}
	\label{sub: algebraic_eq}
	% ================= Derivatives of F ========================
	The structure of the source terms together with the solution ansatz allows the differential equation~\eqref{eq:Rho_kp_differential_equation} to be reduced to a linear system of algebraic equations relating the polynomial coefficients of $P$ and $Q$ to the boundary data $d_{k,p}$. The key step is to factor out the common prefactor $\Phi(y)$ appearing in the ansatz. This is possible because the derivatives of $\Phi(y)$ can be written as
	\begin{subequations}
		\begin{align}
			\partial_y \Phi(y) &= \frac{A(y)}{(1-y^2)}\Phi(y),\\
			\partial_y^2 \Phi(y) & = \frac{B(y)}{(1-y^2)^2} \Phi(y),
		\end{align}
	\end{subequations}
	where
	\begin{subequations}
		\begin{align}
			A(y) & = - m (1-y)  - 2 s y,\\
			B(y) & = A^2(y) + m(1-y)^2- 2s(1+y^2),
		\end{align}
	\end{subequations}
	and $s = \frac{1 - (np\,\mathrm{mod }\, 2)}{2}$.
	%
	% =============== D \rho in terms of P and \Phi =========
	Using these identities, the operator $\mathcal{D}$ in~\eqref{eq:Differential_operator} applied in $\rho_{k,p}(y)$ can be expressed in the factored form
	\begin{equation}
		\label{eq:Drho_kp_in_terms_of_A_and_B}
		\begin{aligned}
			\mathcal{D} \rho_{k,p}(y) %& = [y - 2(1-y^2)(1+y^2)\partial_y + y(1-y^2)^2 \partial_y^2](\Phi  P_{m + \delta_{p,0} - 2s} )\nonumber\\
			& = \Phi (y) \Big[y(1-y^2)^2 \partial_y^2 + 2(1-y^2)\big(y A(y) - (1+y^2)\big)\partial_y  \\
			& + y(1+B(y))- 2 (1+y^2)A(y)\Big]P_{m + \delta_{p,0} - 2s}(y).
		\end{aligned}
	\end{equation}
	%
	
	% == Q polynomial equation,  M_0 and M_1 ==============
	The factored expression~\eqref{eq:Drho_kp_in_terms_of_A_and_B}  together with the differential equation~\eqref{eq:Rho_kp_differential_equation} yields the following relation between the polynomials  $P_m(y)$ and $Q_m(y)$,
	\begin{align}
		\label{eq:Master_poly_equations}
		Q_{m -2s + 1}(y) &= \big(\mathcal{I}_0(y) + \mathcal{I}_1(y) \partial_y + \mathcal{I}_2(y)\partial_y^2 \big)P_{m + \delta_{p,0} - 2s}(y)  - 2 z_k y \delta_{p,0}(1 + y^2)(1+y)^m,
	\end{align}
	where 
	\begin{subequations}
		\begin{align}
			\mathcal{I}_0(y) &= 2m + y M_0 - 2m(m-2s)y^2 + y^3 M_1,\\
			\mathcal{I}_1(y) &= -2 - 2my + 2(m-2s)y^2 + 2my^3 - 2(m-1-2s)y^4 ,\\
			\mathcal{I}_2(y) &= y(1-y^2)^2,
		\end{align}
	\end{subequations}
	and the constants $M_0$ and $M_1$ are given by 
	\begin{subequations}
		\begin{align}
			M_0 & = 1-m(1-m) +2s - n^2 p^2,  \\
			M_1 & =  m^2 + 2s(1+2s)  - m(1+4s).
		\end{align}
	\end{subequations}
	
	% ========= Degree mismatch ======================
	
	At first glance, the system of equations arising from~\eqref{eq:Master_poly_equations} appears overdetermined. The $m-2s+2$ coefficients $b_i$ of~$Q$, together with the boundary condition $a_0 = d_{k,p}$, provide $N_{\text{eq}} = m-2s+3$ equations, whereas for $p>0$ the number of unknowns, namely the coefficients $a_i$ of $P$, is $N_{\text{unk}} = m-2s+1$. For $p=0$ there is also an additional unknown, $z_k$. However, the right-hand side then exceeds the left-hand side in degree, and the vanishing of the coefficients of $y^{l}$ with $l>m$ fixes $z_k = a_m$, so $z_k$ does not enter the count. Hence
	\begin{equation}
		\label{eq:N_eq-N_unk}
		N_{\text{eq}} - N_{\text{unk}} = 2 - \delta_{p,0}.
	\end{equation}

	However, equation~\eqref{eq:N_eq-N_unk} assumes that the coefficients $b_i$ of $Q$ are independent, which is not the case. The perturbative equations~\eqref{eq:Rho_kp_differential_equation} inherit geometric consistency conditions from the minimal surface equation~\eqref{eq:Differential_equation_rho_y}. These requirements impose nontrivial constraints on the source coefficients $b_i$, since $S_k$ depends on $\{\rho_{j}\}_{j<k}$. Although these constraints are not derived in closed form from~\eqref{eq:Differential_equation_rho_y}, they emerge from the solvability conditions of the algebraic system and take the form
	\begin{subequations}
		\label{eq:b_0_and_b_1_constraint}
		\begin{align}
			\text{if } p=0: & \quad b_0 = b_0(b_1, b_2, \ldots, b_m)\\
			\text{if } p>0: & \quad \left\{\begin{array}{c}
				b_0 = b_0(b_2, b_3, \ldots, b_{m + (np\,\mathrm{mod}\,2)} ), \\
				b_1 = b_1(b_2, b_3, \ldots, b_{m + (np\,\mathrm{mod}\,2)}),
			\end{array}\right.
		\end{align}
	\end{subequations}
	where the constraints on $b_0$ and $b_1$ for $p>0$ correspond precisely to the excess equations counted in~\eqref{eq:N_eq-N_unk}.
	
	% === Explicit system of equations ========
	Collecting the coefficients of $y^i$ in~\eqref{eq:Master_poly_equations} with the constraints $a_m=z_k$ when $p=0$ and $a_0 = d_{k,p}$ from the boundary conditions~\eqref{eq:Boundary_conditions}, we obtain the algebraic system
	\begin{equation}
		\label{eq:Algebraic_system}
		\boldsymbol{b} = \boldsymbol{{\Gamma}}\cdot \boldsymbol{a},
	\end{equation}
	where $\boldsymbol{b} = (b_0, b_1, \ldots, b_{m + (np\, \mathrm{mod}\, 2)}, d_{k,p})$ combines the source polynomial coefficients of $Q$ and boundary data, $\boldsymbol{a} = (a_0,a_1, \ldots, a_{m +\delta_{p,0} - 2s   })$ contains the unknown polynomial coefficients of $P$, and $\boldsymbol{\Gamma}$ is a matrix whose general entries are given by
	\begin{equation}
		\label{eq:Gamma_matrix}
		\begin{aligned}
			\Gamma_{i,i}   & = 2 m (1-i)  - 2\delta_{i,m}\delta_{p,0}\left(\binom{m}{m-1} + \binom{m}{m-3}\right),        \\
			\Gamma_{i,i+1} & = (i+1)(i-2)  - 2\delta_{i,m-1}\delta_{p,0}\left(\binom{m}{m-2} + \binom{m}{m-4}\right), \\
			\Gamma_{i,i-1} & = M_0 +2 (m-2s)(i-1)- 2(i-1)(i-2) ,                                                          \\
			\Gamma_{i,i-2} & = 2 m [(i-2) - (m-2s) ],                                                                     \\
			\Gamma_{i,i-3} & = M_1 - 2(m-1-2s)(i-3) + (i-3)(i-4) ,                                                         \\
			\Gamma_{i,m}   & =   - 2\delta_{p,0}\left(\binom{m}{i-1} + \binom{m}{i-3}\right), \quad 0\le i \le m-2,\\
			\Gamma_{m + (np\, \mathrm{mod}\,2) + 1, j} & = \delta_{j,0}.
		\end{aligned}
	\end{equation}
	
	% ==== Solvability condition and examples ==============
	The system~\eqref{eq:Algebraic_system} admits a solution if $\boldsymbol{b}$ is orthogonal to every vector in the left null space of $\boldsymbol{\Gamma}$, i.e., $\boldsymbol{b}\perp \ker (\boldsymbol{\Gamma}^T )$. After verifying whether these conditions are satisfied, we omit the rows of the system related to $b_0$ when $p=0$, and $b_0$ and $b_1$ if $p\neq 0$. The resulting reduced matrix is square, and the corresponding system has a unique solution. Appendix~\ref{app:Algebric_system} carries out this procedure explicitly for the ellipse at order $\epsilon^2$. 
	
	\subsection{Regularized area}
	
	% =========== Expansion of the area functional ==============
	The system described by the matrix~\eqref{eq:Gamma_matrix} can be constructed and solved using symbolic computation software such as \textit{Wolfram Mathematica}. Once the solution for $\rho (y, \theta)$ is obtained through order $\epsilon^k$, the regularized area~\eqref{eq:Regularized_Wilson_loop_explicitly} is computed. Introducing the rescaled cutoff $\bar{\xi} \equiv \frac{\xi}{z_{\star}}$ into the integration limits $y \in (\bar{\xi}, 1)$ of~\eqref{eq:Nambu--Goto_action}, one obtains the expansion of the regularized area~\eqref{eq:Regularized_Wilson_loop_explicitly},
	\begin{equation}
		\tilde{A}(\Sigma_2) = \sum_{i = 0}^k\epsilon^i A^{(i)}_{\bar{\xi}} - \frac{\mathscr{L}(\mathcal{C})}{\xi}+ \mathcal{O}(\epsilon^{k+1}),
	\end{equation}
	where the contour length $\mathscr{L}(\mathcal{C})$ is expanded to the same order. For the parametrization~\eqref{eq:N_mode_rho_y_equal_0}, it reads
	\begin{equation}
		\begin{aligned}
			\mathscr{L}(\mathcal{C}) & = \int_0^{2\pi} \sqrt{\rho^2(\theta) + {(\partial_\theta\rho(\theta))}^{2}}\dd \theta\\
			&	= 2\pi  + 2\pi \epsilon d_{1,0} + \pi \epsilon^2 \left(  2 d_{2,0} + \frac{n^2}{2} d_{1,1}^2\right) + \mathcal{O}(\epsilon^3).
		\end{aligned}
	\end{equation}
	
	% =========== Structure of the integrals ===================
	The coefficients $A^{(i)}_{\bar\xi}$ follow from expanding the Nambu--Goto action~\eqref{eq:Nambu--Goto_action} about the circular background solution. After substituting~\eqref{eq:General_ansatz_rho_k} and integrating over $\theta\in[0,2\pi)$, the orthogonality of $\{\cos(np\theta)\}$ leaves only the mode $\rho_{k,0}$ in the term linear in $\rho_k$, while the modes $\rho_{k',p>0}$ of lower orders $k'<k$ enter only through quadratic and higher-order products.
	In terms of the first variation of the Lagrangian density~\eqref{eq:Nambu--Goto_action} about the circular solution, which for a $\theta$-independent perturbation $f(y)$ reads
	\begin{align}
		\mathcal{L}_1 f(y) &\equiv \frac{\dd}{\dd\alpha}\mathcal{L}[\rho_0+\alpha f]\Big|_{\alpha=0, z_\star = 1} =\frac{f(y)}{y^2 \sqrt{1-y^2}} - \frac{\sqrt{1-y^2}}{y}\, \partial_y f(y)  \nonumber\\
		= & -\partial_{y}\left(\frac{\sqrt{1-y^2}}{y} f(y)\right),
	\end{align}
	the first few coefficients in the area expansion take the form
	\begin{subequations}
		\label{eq:Area_coefficients}
		\begin{align}
			A^{(0)}_{\bar\xi} &= 2\pi \int_{\bar\xi}^1 \frac{\dd y}{y^2}, \\
			\label{eq:A_1 expression}
			A^{(1)}_{\bar\xi} &= 2\pi \int_{\bar\xi}^1 \left( \mathcal{L}_1 \rho_{1,0} - \frac{(1+y^2)\, z_1}{y^2} \right) \dd y, \\
			A^{(2)}_{\bar\xi} &= 2\pi \int_{\bar\xi}^1 \bigg[ \mathcal{L}_1 \rho_{2,0} - \frac{(1+y^2)\, z_2}{y^2}
			- \frac{\rho_{1,0}}{y^2\sqrt{1-y^2}} \Big( (1+y^2)\, z_1 + y\sqrt{1-y^2}\, \rho'_{1,0} \Big) \nonumber\\
			&\qquad + \frac{\rho'_{1,0}}{2y^2} \Big( 2y\sqrt{1-y^2}\,(3-y^2)\, z_1 + (1-y^2)^2 \rho'_{1,0} \Big)
			+ \frac{z_1^2}{2y^2}\,(2 + 5y^2 - y^4) \nonumber\\
			&\qquad + \frac{1}{4y^2} \Big( n^2 \rho_{1,1}^2 - 2y\, \rho_{1,1} \rho'_{1,1} + (1-y^2)^2 \rho_{1,1}^{\prime 2} \Big) \bigg] \dd y, \\
			\label{eq:A_3 integral}
			A^{(3)}_{\bar\xi} &= 2\pi \int_{\bar\xi}^1 \left( \mathcal{L}_1 \rho_{3,0} - \frac{(1+y^2)\, z_3}{y^2} + \ldots \right) \dd y,
		\end{align}
	\end{subequations}
	where the ellipsis in~\eqref{eq:A_3 integral} denotes quadratic and cubic combinations of $\{\rho_{1,p}, \rho_{2,p}\}$ and $z_1, z_2$. The coefficients $z_k$ of the maximal depth appear explicitly because the rescaled coordinate $y=z/z_\star$ introduces $z_\star$ in the Lagrangian density and in the cutoff $\bar\xi=\xi/z_\star$. At linear order in $z_k$, this dependence gives the term $-(1+y^2)z_k/y^2$ in each $A^{(k)}_{\bar\xi}$.
	
	% =========== Show that A_1 = 0 ===========================
	The first correction $A_{1}$ for the deformed circular contour can be computed explicitly using~\eqref{eq:A_1 expression}, given that $\rho_{1,0}(y) = d_{1,0}\sqrt{1-y^2}$ and $z_1 = d_{1,0}$ from the homogeneous solution~\eqref{eq:Rho_k0_homogeneous}. Evaluating the integral, we obtain
	\begin{align}
		{A^{(1)}_{\bar{\xi}}} ={2\pi} d_{1,0}\left(\frac{{1 - \bar{\xi}^2}}{\bar{\xi}} -\frac{1}{\bar{\xi}} + \bar{\xi}\right) = 0.
	\end{align}
	This vanishing actually holds for any deformation of the circle. For minimal surfaces in hyperbolic space $\mathbb H^3$, the regularized area satisfies the Gauss--Bonnet-type identity $\tilde A = - 2\pi \chi (\Sigma_2) - \frac{1}{2}\int_{\Sigma_2} |\hat K|^2 \dd A$, where $\hat K$ is the trace-free second fundamental form~\cite{Alexakis:2010zz}. For disk topology, $\tilde A \leq -2\pi$, with equality only for the totally geodesic hemisphere.  The circular contour maximizes $\tilde A$, so that the first-order variation vanishes and the quadratic coefficient is non-positive, as discussed below.  The same vanishing occurs at weak coupling, where the linear term is $\mathcal W_1^{(1)}=\mathcal O(\eta)$---see equation~\eqref{eq:W_1-1}. 
	
	%========== Generic example for n=2, n=3, n=4 ===========
	The algebraic method described in Section~\ref{sub: algebraic_eq} can be applied to compute the function $\rho_{k,p}(y)$ and the regularized area for any given boundary data $\{d_{k,p}\}$ in~\eqref{eq:N_mode_rho_y_equal_0}, provided that the parameter $n$ is specified. Although the perturbative order $k$ and the Fourier mode $p$ vary throughout the calculation, the value of $n$ must be fixed from the outset because it determines the structure of the matrix $\boldsymbol{{\Gamma}}$ in~\eqref{eq:Algebraic_system} and the polynomial degrees $m_{n,k}$.  We therefore denote the regularized area for an $n$-fold rotationally symmetric contour by $\tilde{A}^{(n)}$, with the corresponding maximal bulk depth $z_\star^{(n)}$. As an example, we give explicit expressions for these quantities at $n=2,\,3,$ up to $\mathcal{O}(\epsilon^5)$:
	% n = 2 ----------------------------
	\begin{subequations}
		\begin{align}
			\tilde{A}^{(n=2)} & = -2\pi  - 3\pi  \epsilon^2 d_{1,1}^2 + 6\pi \epsilon^3 d_{1,1}(d_{1,0} d_{1,1} - d_{2,1}) \nonumber\\&- \frac{3}{40}\pi \epsilon^4 \Big(120 d_{1,0}^2d_{1,1}^2 - 17 d^4_{1,1} - 160 d_{1,0}d_{1,1}d_{2,1} - 80 d^2_{1,1}(d_{2,0}+3 d_{2,2}) \\&+ 40 (d_{2,1}^2 + 10 d^2_{2,2}) + 80 d_{1,1}d_{3,1} \Big) + \mathcal{O}(\epsilon^5),\nonumber\\
			%-------------------------------------------
			z^{(n=2)}_{\star} & = 1 +  \epsilon d_{1,0} -\frac{1}{4} \epsilon^2 \left( d_{1,1}^2-4 d_{2,0} \right) + \frac{1}{4} \epsilon^3 \left( d_{1,0} d_{1,1}^2 - 2 d_{1,1} d_{2,1} + 4 d_{3,0} \right) \nonumber\\
			&+ \frac{1}{80} \epsilon^4 \left( -20 d_{1,0}^2 d_{1,1}^2 + 3 d_{1,1}^4 + 20 d_{1,1}^2 d_{2,0} + 40 d_{1,0} d_{1,1} d_{2,1} - 20 d_{2,1}^2\right.\\ &\left. - 12 d_{1,1}^2 d_{2,2} - 20 d_{2,2}^2 - 40 d_{1,1} d_{3,1} + 80 d_{4,0} \right) + \mathcal{O}(\epsilon^5),\nonumber
		\end{align}
	\end{subequations}
	
	% n = 3 ----------------------------
	\begin{subequations}
		\begin{align}
			\tilde{A}^{(n=3)}& =   -2 \pi- 12 \pi \epsilon^2 d_{1,1}^2 + 24 \pi \epsilon^3 d_{1,1} \left( d_{1,0} d_{1,1} - d_{2,1} \right) \nonumber\\
			&- \frac{3}{560} \pi \epsilon^4 \Big( 6720 d_{1,0}^2 d_{1,1}^2 - 5143 d_{1,1}^4 - 8960 d_{1,0} d_{1,1} d_{2,1} \\
			&- 280 d_{1,1}^2 (16 d_{2,0} + 43 d_{2,2}) + 560 (4 d_{2,1}^2 + 35 d_{2,2}^2) + 4480 d_{1,1} d_{3,1} \Big)  + \mathcal{O}(\epsilon^5),\nonumber\\
			% ----------------------------------------
			z_\star^{(n=3)} & =  1 + \epsilon d_{1,0} - \frac{1}{4} \epsilon^2 \left( d_{1,1}^2 - 4 d_{2,0} \right) + \frac{1}{4} \epsilon^3 \left( d_{1,0} d_{1,1}^2 - 2 d_{1,1} d_{2,1} + 4 d_{3,0} \right) \nonumber \\
			&- \frac{1}{140} \epsilon^4 \Big( 35 d_{1,0}^2 d_{1,1}^2 - 16 d_{1,1}^4 - 70 d_{1,0} d_{1,1} d_{2,1} + d_{1,1}^2 (64 d_{2,2} - 35 d_{2,0}) \\
			&+ 70 d_{1,1} d_{3,1} + 35 (d_{2,1}^2 + d_{2,2}^2 - 4 d_{4,0}) \Big) + \mathcal{O}(\epsilon^5).\nonumber
		\end{align}
	\end{subequations}

	% ============== Interpolation for arbitrary n ===========
	Although it is not possible to determine the analytic expression for $\tilde{A}^{(n)}$ and $z_\star^{(n)}$ for any $n$ directly, the functional form for the first four orders can be obtained by interpolation. Taking into account the expressions up to $n=14$, we obtain
	\begin{align}
		\tilde{A}^{(n)}&  = -2\pi  - \frac{\epsilon^2 \pi d_{1,1}^2 n(n^2-1)}{2} + n(n^2 -1)\pi\epsilon^3 d_{1,1}(d_{1,0}d_{1,1} - d_{2,1}) \nonumber\\
		& + \pi \epsilon^4 \bigg[-\frac{3}{2}n(n^2-1)d_{1,0}^2 d_{1,1}^2 - \frac{10 n  - 55 n^3 + 86 n^5 - 23 n^7}{32(4n^2-1)}d_{1,1}^4  +n (n^2-1)d_{1,1}^2 d_{2,0}\nonumber\\
		&+ 2 n (n^2-1)d_{1,0} d_{1,1} d_{2,1} + n\left(\frac{5n^2}{2}-1\right)d_{1,1}^2d_{2,2} - \frac{1}{2}n(n^2-1)d_{2,1}^2 -n(4n^2-1) d_{2,2}^2 \nonumber\\
		\label{eq:Generalized_area}
		& -n(n^2-1)d_{1,1}d_{3,1}\bigg] + \mathcal{O}(\epsilon^5),
	\end{align}

	and
	\begin{equation}
		\begin{aligned}
			z_\star^{(n)} &= 1  + \epsilon d_{1,0} + \epsilon^2\left(d_{2,0} - \frac{1}{4}d_{1,1}^2\right) + \epsilon^3 \left(d_{3,0} - \frac{1}{2}d_{1,1}d_{2,1} + \frac{1}{4}d_{1,0}d_{1,1}^2\right)\\
			& +\frac{1}{4} \epsilon^4\left(4d_{4,0} -d_{1,0}^2 d_{1,1}^2 + d_{1,1}^2d_{2,0} + 2d_{1,0}d_{1,1}d_{2,1} -d_{2,1}^2 - d_{2,2}^2  \right. \\&\left.-2d_{1,1}d_{3,1} +\frac{(n^2-1)^2}{4(4 n^2 -1)}d_{1,1}^4 - \frac{(n^2-1)^2}{(4n^2-1)} d_{1,1}^2 d_{2,2}\right) + \mathcal{O}(\epsilon^5).
		\end{aligned}
	\end{equation}
	
	% ============== High terms in k============================
	
	Higher-order terms in the $\epsilon$-expansion can be computed at fixed $n$, but the process of obtaining closed-form expressions for arbitrary $n$ becomes difficult. One obstacle is that the degree of the polynomials entering the solution grows rapidly with $m_{n,k}$ as defined in \eqref{eq:M_nk}. 
	A second difficulty arises from the rational interpolation in $n$ used to reconstruct general expressions for $\tilde{A}$. The number of sample points required for the interpolation grows with the perturbative order, although the precise scaling of this growth is not yet understood. 
	
	Substituting~\eqref{eq:Generalized_area} into~\eqref{eq:Regularized_Wilson_loop_explicitly} gives the deformation-dependent part of the Wilson loop at leading order in the strong-coupling expansion,
	\begin{equation}
		\label{eq:lnW_strong}
		\ln\frac{\langle\mathcal{W}(\mathcal{C})\rangle}{\langle\mathcal{W}(\mathrm{circle})\rangle}
		= -\frac{\sqrt{\lambda}}{2\pi}\left(\tilde{A}^{(n)} + 2\pi\right) + \mathcal{O}(\lambda^0)
		= \sqrt\lambda\sum_{k=2}^{4}\epsilon^k w_k + \mathcal{O}(\epsilon^5,\lambda^0),
	\end{equation}
	with
	\begin{subequations}
		\label{eq:w_k_strong}
		\begin{align}
			w_2 &= \frac{n(n^2 - 1)}{4}\, d_{1,1}^2, \\
			w_3 &= -\frac{n(n^2-1)}{2}\, d_{1,1}\left(d_{1,0}d_{1,1} - d_{2,1}\right), \\
			w_4 &= \frac{n(n^2-1)}{4}\Big(3d_{1,0}^2 d_{1,1}^2 + d_{2,1}^2 - 4d_{1,0}d_{1,1}d_{2,1} + 2d_{1,1}d_{3,1} - 2d_{1,1}^2 d_{2,0}\Big) \nonumber\\
			&\qquad + \frac{n(4n^2-1)}{2}\,d_{2,2}^2 - \frac{n(5n^2-2)}{4}\,d_{1,1}^2 d_{2,2}
			+ \frac{n\big(10 - 55n^2 + 86n^4 - 23n^6\big)}{64(4n^2-1)}\,d_{1,1}^4.
		\end{align}
	\end{subequations}

	The comparison with the weak-coupling result~\eqref{eq:lnW_weak}, expressed in terms of the Bremsstrahlung function, is carried out in Section~\ref{Sec:Discussion}.
	
	\section{Applications: the hypocycloidal and the wavy deformations}
	\label{sec:Applications}
	
	% =========== Contours what will be discussed ===========.
	
	In this section, we apply the method developed above to the two representative families of contours introduced in Section~\ref{sec:Contours} and illustrated in Fig.~\ref{fig:contours}. The first, parametrized by~\eqref{eq:Hypo_para}, interpolates between the circle ($\epsilon=0$) and the $n$-hypocycloid ($\epsilon = 1$), while the second corresponds to the class of wavy deformations defined in~\eqref{eq:wavy_para}. The two families differ in their geometry. The hypocycloidal family terminates at $\epsilon=1$ on a contour with $n$ cusps, where the derivative $|X_{\text{hypo}}'(\tau)|=|1-\epsilon\, e^{-in\tau}|$ vanishes, whereas the wavy contours develop $n$ petals but remain smooth for every real $\epsilon$, since $|X_{\text{wavy}}'(\tau)| = |X_{\text{wavy}}(\tau)|\sqrt{1+n^2\epsilon^2\sin^2 n\tau}$ never vanishes.

	% ======== Algorithm ===================
	To compute the minimal surface and the corresponding regularized area for these cases, we developed a \textit{Wolfram Mathematica} notebook, included in the supplementary material, that automates all intermediate stages of the perturbative construction. It recursively evaluates the embedding functions $\rho_{k,p}(y)$ and extracts the regularized area for a given $n$ and perturbative truncation order (\texttt{kOrder}). The framework also accommodates other contours satisfying~\eqref{eq:N_mode_rho_y_equal_0} through appropriate modification of the boundary conditions.  
	
	% ========Tables of regularized areas and comments ==========================	
	We generated Tables~\ref{tab:hypocycloid_areas} and~\ref{tab:symmetric_wavy_areas}, which collect the regularized areas for the hypocycloidal and symmetric wavy deformations at several values of $n$ up to $\mathcal{O}(\epsilon^6)$. For the wavy case, our results agree with those of~\cite{Dekel:2015bla}, as expected from the classical equivalence of the Nambu--Goto and Polyakov actions.  For the hypocycloids, the two results also agree, although the comparison is not immediate, since the contour of~\cite{Dekel:2015bla} differs from~\eqref{eq:Hypo_para} by a global rescaling and by the choice of deformation parameter. Once the two parameters are related by $\epsilon = -(n-1)\epsilon_D/(2+\epsilon_D)$,  where $\epsilon_D$ denotes the deformation parameter of~\cite{Dekel:2015bla}, the two results coincide.
	
	%--------Hypocyloid ------------------------------
	%   1 - Table of regularized areas
	\begin{table}[!ht]
		\centering
		\renewcommand{\arraystretch}{1.6}
		\setlength{\tabcolsep}{12pt}
		\begin{tabular}{cc}
			\toprule
			$n$ & \multicolumn{1}{c}{$\tilde{A}$} \\
			\midrule
			$2$  & $-2\pi - 3\pi\,\epsilon^2 - \dfrac{57\pi}{20}\,\epsilon^4 - \dfrac{3981\pi}{1400}\,\epsilon^6 -\dfrac{225121  \pi \epsilon^8}{78400} +  \mathcal{O}(\epsilon^{10})$ \\[6pt]
			$3$  & $-2\pi - 3\pi\,\epsilon^2 - \dfrac{663\pi}{280}\,\epsilon^4 - \dfrac{310817\pi}{156800}\,\epsilon^6  - \dfrac{8739256557\pi \epsilon^8}{5022617600} + \mathcal{O}(\epsilon^{10})$ \\[6pt]
			$4$  & $-2\pi - \dfrac{10\pi}{3}\,\epsilon^2 - \dfrac{493\pi}{189}\,\epsilon^4 - \dfrac{3696802\pi}{1702701}\,\epsilon^6 + \mathcal{O}(\epsilon^8)$ \\[6pt]
			$5$  & $-2\pi - \dfrac{15\pi}{4}\,\epsilon^2 - \dfrac{8355\pi}{2816}\,\epsilon^4 - \dfrac{2454615\pi}{991232}\,\epsilon^6 + \mathcal{O}(\epsilon^8)$ \\[6pt]
			$6$  & $-2\pi - \dfrac{21\pi}{5}\,\epsilon^2 - \dfrac{240573\pi}{71500}\,\epsilon^4 - \dfrac{465022373527\pi}{165125675000}\,\epsilon^6 + \mathcal{O}(\epsilon^8)$ \\[6pt]
			$\vdots$  & $\vdots$\\
			$10$     & $-2\pi - \frac{55 \pi \epsilon^2}{9} - \frac{1965805 \pi \epsilon^4}{387828} -\frac{32080472595005 \pi \epsilon^6}{7512171737112}  + \mathcal{O}(\epsilon^8)$ \\[6pt]
			\midrule
			% Vertical centering of 'Pattern' across two rows
			\multirow{1}{*}{\text{Pattern}} & $-2\pi - \dfrac{n(n+1)}{2(n-1)}\pi \epsilon^2 - \dfrac{n (57  n^5 - 103  n^4 + 43  n^3 + 51  n^2 - 16  n - 8)}{32 (n - 1)^3 (4n^2 - 1)} \pi \epsilon^4 + \mathcal{O}(\epsilon^6)$ \\
			\bottomrule
		\end{tabular}
		\caption{Regularized area for minimal surface defined by a family of boundary contours~\eqref{eq:Hypo_para} interpolating between the circle and an $n$-cusped hypocycloid.}
		\label{tab:hypocycloid_areas}
	\end{table}
	
	% -------- Symmetric wavs ----------------
	\begin{table}[!ht]
		\centering
		\renewcommand{\arraystretch}{2.0}
		\setlength{\tabcolsep}{14pt}
		\begin{tabular}{cc}
			\toprule
			$n$ & $\tilde{A}$ \\
			\midrule
			$2$  & $-2\pi - 3 \pi \epsilon^2 + \dfrac{93 \pi \epsilon^4}{20} - \dfrac{50143 \pi \epsilon^6}{4200} + \dfrac{510139 \pi \epsilon^8}{14400} + \mathcal{O}(\epsilon^{10})$ \\
			$3$  & $-2\pi - 12 \pi \epsilon^2 + \dfrac{1404 \pi \epsilon^4}{35} - \dfrac{4386231 \pi \epsilon^6}{19600} + \dfrac{45931984173 \pi \epsilon^8}{31391360} + \mathcal{O}(\epsilon^{10})$ \\
			$4$  & $-2\pi - 30 \pi  \epsilon^2 + \dfrac{1230 \pi  \epsilon^4}{7} - \dfrac{36271628 \pi \epsilon^6}{21021} + \mathcal{O}(\epsilon^8)$ \\
			$5$  & $-2 \pi - 60 \pi \epsilon^2 + \dfrac{6000 \pi \epsilon^4}{11} - \dfrac{338815625 \pi \epsilon^6}{40656} + \mathcal{O}(\epsilon^8)$ \\
			$6$  & $-2\pi - 105 \pi \epsilon^2 + \dfrac{783405 \pi \epsilon^4}{572} - \dfrac{1588661293347 \pi \epsilon^6}{52840216} + \mathcal{O}(\epsilon^8)$ \\
			$\vdots$  & $\vdots$ \\
			$10$     & $ - 2\pi  - 495 \pi \epsilon^2 + \frac{9491625 \pi \epsilon^4}{532} - \frac{413919593884375 \pi \epsilon^6}{381657864} + \mathcal{O}(\epsilon^8)$ \\
			\midrule
			\multirow{1}{*}{\text{Pattern}} & $-2\pi - \dfrac{n(n^2-1)}{2}\pi \epsilon^2  + \frac{ 23 n^7- 22 n^5 -n^3  }{32(4n^2 - 1)}\pi \epsilon^4 + \mathcal{O}(\epsilon^6)$  \\
			\bottomrule
		\end{tabular}
		\caption{Regularized areas for minimal surfaces defined by $n$-fold symmetric wavy contour parametrized by~\eqref{eq:wavy_para}.}
		\label{tab:symmetric_wavy_areas}
	\end{table}
	
	% ============== Epsilon invariance ====================
	Tables~\ref{tab:hypocycloid_areas} and~\ref{tab:symmetric_wavy_areas} reveal that the regularized area is invariant under $\epsilon \rightarrow -\epsilon$ in every case. This follows because the sign reversal can be absorbed by a discrete rotation of the boundary contours~\eqref{eq:Hypo_para} and~\eqref{eq:wavy_para} by $\Delta \tau = \pm\pi/n$, so that $\epsilon$ and $-\epsilon$ describe the same physical configuration. 
	
	%=============== Relating ellipse and hypocycloid =====
	The elliptical contour arises as the $n=2$ case of the hypocycloidal deformation~\eqref{eq:Hypo_para}. The regularized area obtained in~\cite{Azevedo:2025jra} follows from the first row of Table~\ref{tab:hypocycloid_areas} upon relating the hypocycloid deformation parameter $ \epsilon_{\text{hy}}^{n=2}$ to the eccentricity $\epsilon_{\text{ecc}}$ through
	\begin{equation}
		\epsilon_{\text{hy}}^{n=2} = \frac{-2  + \epsilon_{\text{ecc}}^2 + 2 \sqrt{1- \epsilon_{\text{ecc}}^2}}{\epsilon_{\text{ecc}}^2} =  - \frac{\epsilon_{\text{ecc}}^2}{4} - \frac{\epsilon_{\text{ecc}}^4}{8} -\frac{5 \epsilon_{\text{ecc}}^6}{64} + \mathcal{O}(\epsilon_{\text{ecc}}^8).
	\end{equation}
	
\begin{figure}[!ht]
		\centering
		\includegraphics[width=0.7
		\textwidth]{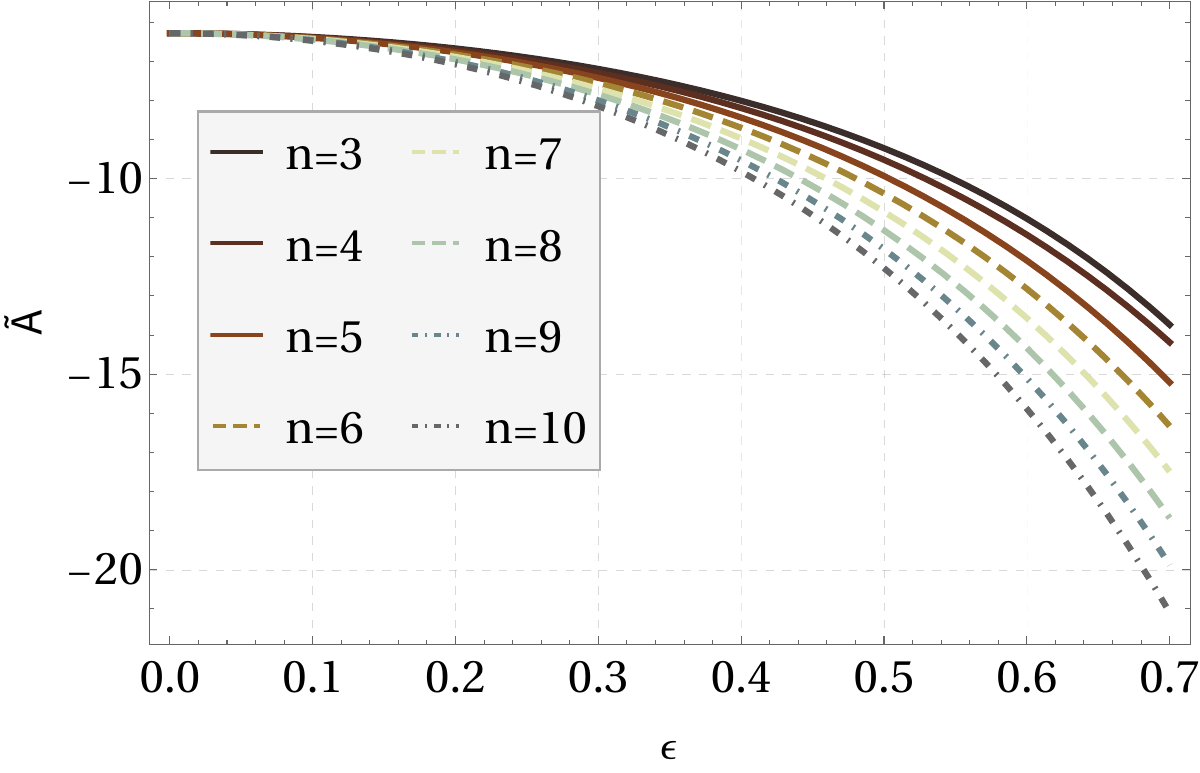}
		\caption{  Regularized area up to  $\mathcal{O}(\epsilon^6)$ of the minimal surface bounded by a contour interpolating the circle and the $n$-hypocycloid for several values of $n$.}
		\label{fig:hypoareas}
	\end{figure}

\begin{figure}[!ht]
		\centering
		\begin{subfigure}{0.47\textwidth}
			\centering
			\includegraphics[width=1.\textwidth]{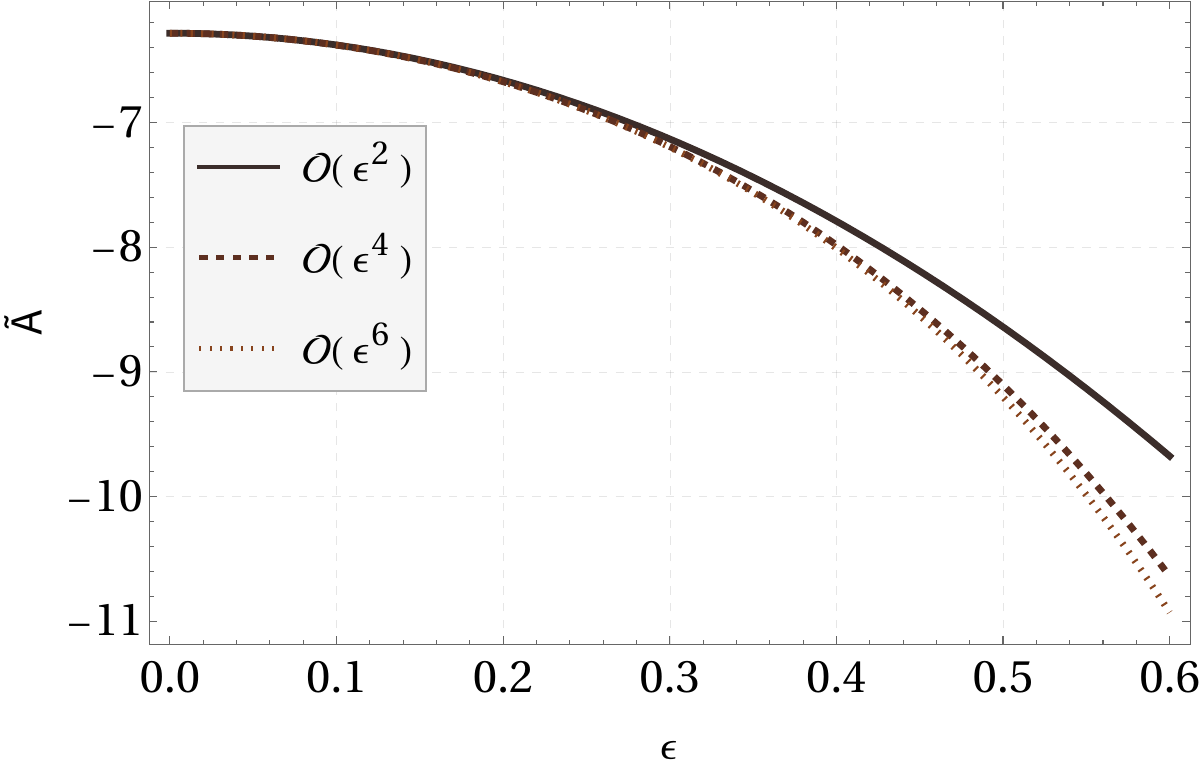}
			\caption{}
			\label{subfig:hypon3}
		\end{subfigure}
		\hfill
		\begin{subfigure}{0.47\textwidth}
			\centering
			\includegraphics[width=1.\textwidth]{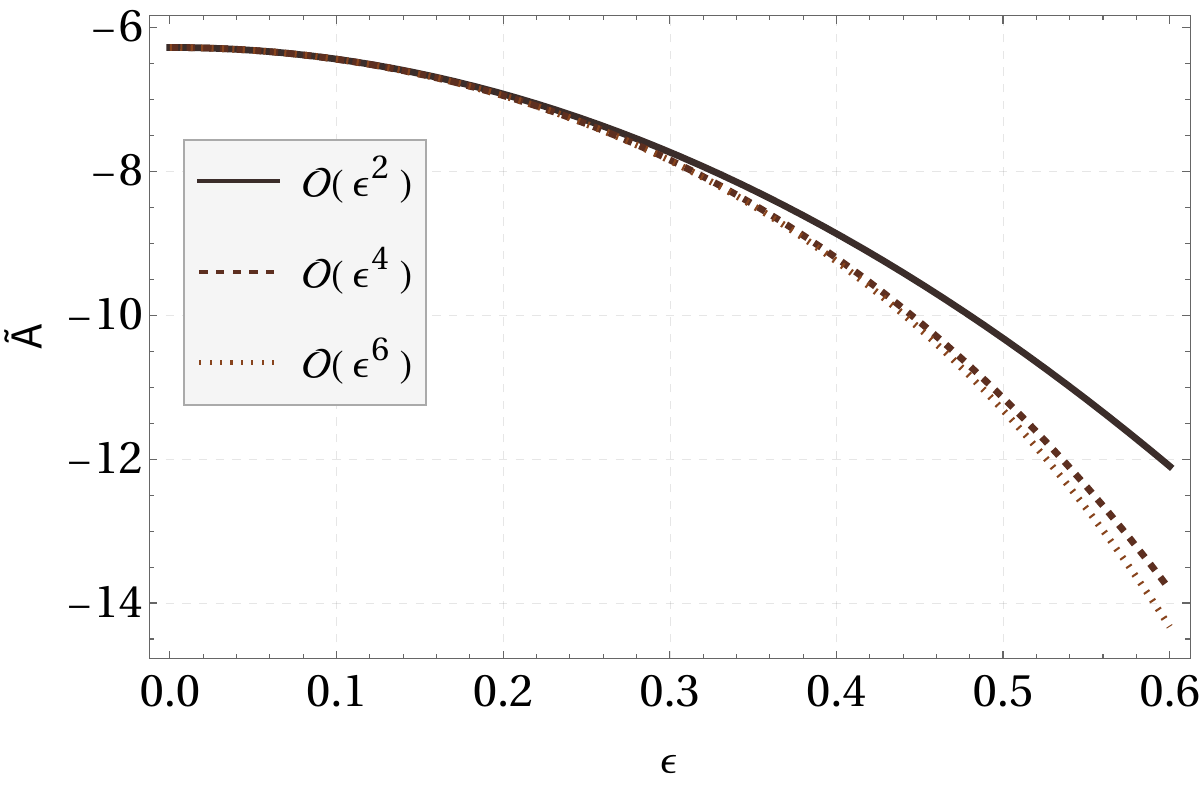}
			\caption{}
			\label{subfig:hypon8}
		\end{subfigure}
		\hfill
		\begin{subfigure}{0.47\textwidth}
			\centering
			\includegraphics[width=\textwidth]{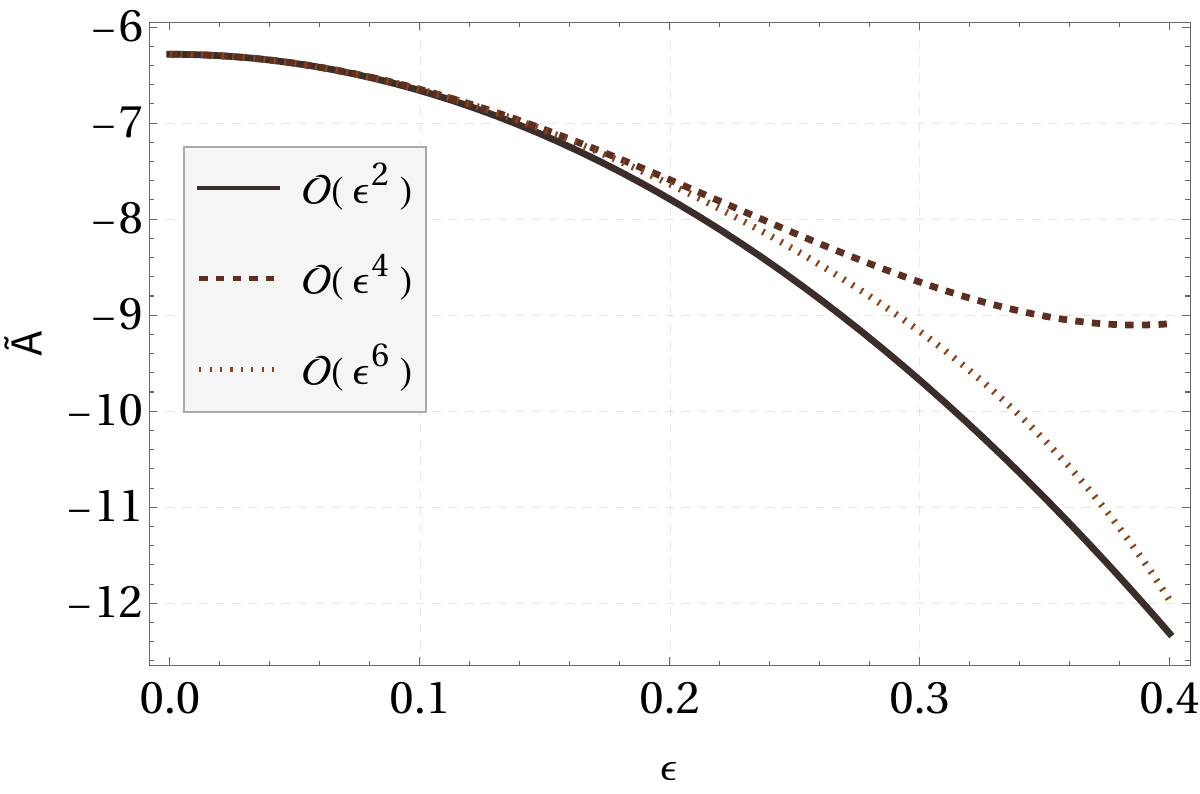}
			\caption{}
			\label{subfig:symn3}
		\end{subfigure}
		\hfill
		\begin{subfigure}{0.47\textwidth}
			\centering
			\includegraphics[width=\textwidth]{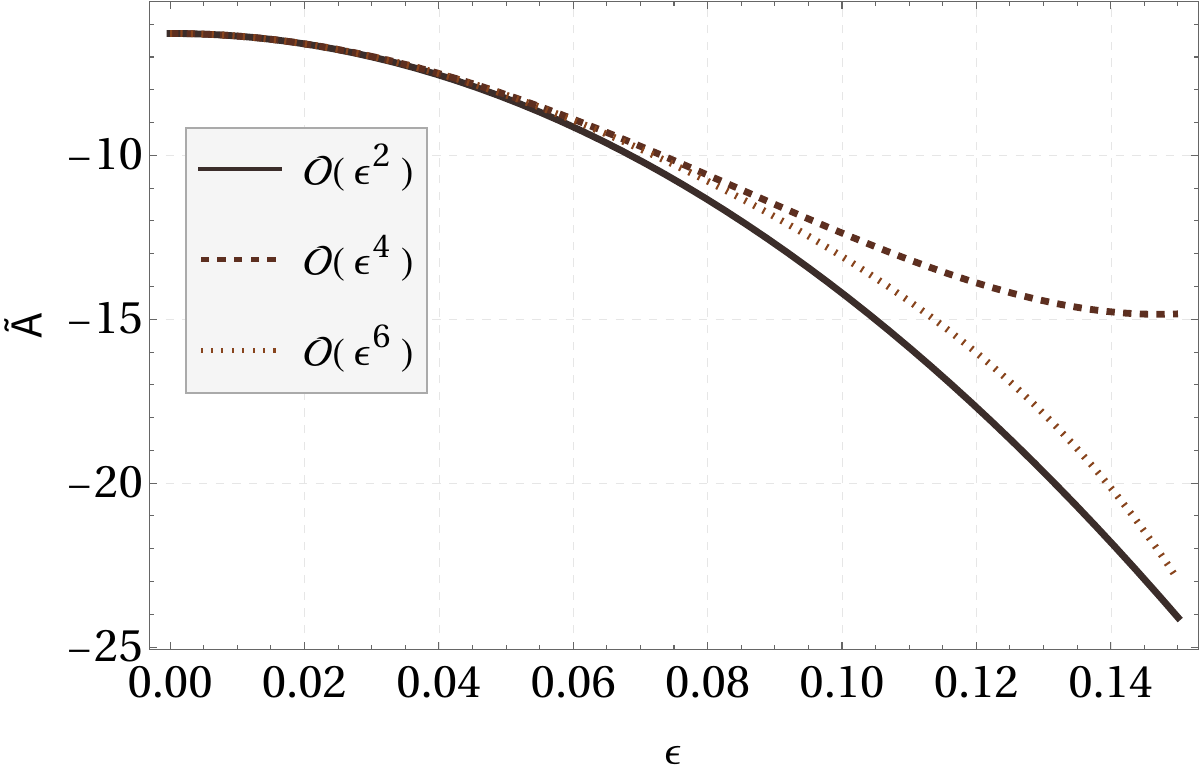}
			\caption{}
			\label{subfig:symn8}
		\end{subfigure}
		\caption{ Partial sums of the regularized area truncated at $\mathcal{O}(\epsilon^2)$, $\mathcal{O}(\epsilon^4)$ and $\mathcal{O}(\epsilon^6)$ for the hypocycloidal deformation with (\ref{subfig:hypon3}) $n=3$ and (\ref{subfig:hypon8}) $n=8$, and for the wavy deformation with (\ref{subfig:symn3}) $n=3$ and (\ref{subfig:symn8}) $n=8$. For the wavy contours the partial sums separate at smaller values of $\epsilon$ as $n$ increases.}
		\label{fig:pertcorr}
	\end{figure}

	% -------- Ratios of consecutive coefficients ----------------
	Although the hypocycloidal and symmetric wavy contours share the same $\mathbb{Z}_n$ symmetry, their perturbative series behave quite differently. First, up to the order computed here, all coefficients $c_{2k}$ of $\epsilon^{2k}$ in the regularized area of the hypocycloidal contours are negative, whereas those of the symmetric wavy contours alternate in sign. Second, the ratios of consecutive coefficients, shown in Table~\ref{tab:coefficient_ratios}, depend differently on $n$. For the hypocycloids they remain of order one and $c_4/c_2$ approaches $57/64$ at large $n$, while for the wavy contours their absolute values grow as $n^2$, with $|c_4/c_2| \simeq 23n^2/64$. Consequently, the curves $\tilde A (\epsilon)$ of the hypocycloidal family share the same form for different $n$ (Figure~\ref{fig:hypoareas}), and their successive partial sums remain close, whereas for the wavy contours the partial sums separate at progressively smaller $\epsilon$ as $n$ increases (Figure~\ref{fig:pertcorr}).
	
	\begin{table}[!ht]
		\centering
		\renewcommand{\arraystretch}{1.6}
		\setlength{\tabcolsep}{10pt}
		\begin{tabular}{ccccc}
			\toprule
			& \multicolumn{2}{c}{Hypocycloid} & \multicolumn{2}{c}{Symmetric wavy} \\
			\cmidrule(lr){2-3}\cmidrule(lr){4-5}
			$n$ & $c_4/c_2$ & $c_6/c_4$ & $c_4/c_2$ & $c_6/c_4$ \\
			\midrule
			$2$  & $0.950$ & $0.998$ & $-1.550$  & $-2.567$ \\
			$3$  & $0.789$ & $0.837$ & $-3.343$  & $-5.579$ \\
			$4$  & $0.783$ & $0.832$ & $-5.857$  & $-9.820$ \\
			$5$  & $0.791$ & $0.835$ & $-9.091$  & $-15.278$ \\
			$6$  & $0.801$ & $0.837$ & $-13.044$ & $-21.952$ \\
			$\vdots$ & $\vdots$ & $\vdots$ & $\vdots$ & $\vdots$ \\
			$10$ & $0.829$ & $0.843$ & $-36.043$ & $-60.787$ \\
			\midrule
			Pattern & $\frac{57n^5 - 103n^4 + 43n^3 + 51n^2 - 16n - 8}{16(n-1)^2(n+1)(4n^2-1)}$ & -- & $-\frac{n^2(23n^2+1)}{16(4n^2-1)}$ & -- \\
			\bottomrule
		\end{tabular}
		\caption{Ratios of consecutive coefficients $c_{2k}$ of $\epsilon^{2k}$ in the regularized areas of Tables~\ref{tab:hypocycloid_areas} and~\ref{tab:symmetric_wavy_areas}. The last row follows from the pattern rows of those tables. For large $n$ the hypocycloidal ratio $c_4/c_2$ approaches $57/64$, whereas the wavy ratio grows as $-23n^2/64$.}
		\label{tab:coefficient_ratios}
	\end{table}
	
	The $n$-dependence at fixed $\epsilon$ is controlled, at leading order, by $n(n^2-1)d_{1,1}^2$, which grows with the angular mode number $ n$, i.e. with the number of oscillations of the contour around the circle. This behavior is qualitatively consistent with the energy emitted by a slowly moving quark, $\Delta E=2\pi B(\lambda)\int\dd t\,\dot v^2$~\cite{Correa:2012at}, which also increases with the frequency of the motion at fixed amplitude. For the wavy contours, $d_{1,1}=1$ is independent of $n$, and $\ln(\langle\mathcal W\rangle/\langle\mathcal W_{\mathrm{ circle}}\rangle)$ increases monotonically with $n$. For the hypocycloids, $d_{1,1}=1/(n-1)$ decreases with $n$, the $\epsilon^2$ coefficients for $n=2$ and $n=3$ coincide, and the $\epsilon^4$ coefficient for $n=2$ is the larger one, so that the monotonic growth sets in only for $n\ge3$, as shown in Fig.~\ref{fig:hypoareas}.
	
	% =========== how perturbative contributions grow ==============
	
\begin{figure}[!ht]
		\centering
		\begin{subfigure}{0.47\textwidth}
			\centering
			\includegraphics[width=\textwidth]{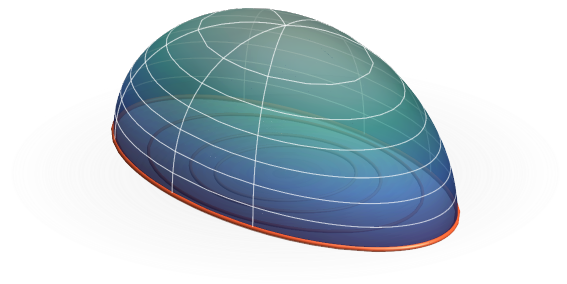}
			\caption{}
			\label{subfig:h_1}
		\end{subfigure}
		\hfill
		\begin{subfigure}{0.47\textwidth}
			\centering
			\includegraphics[width=\textwidth]{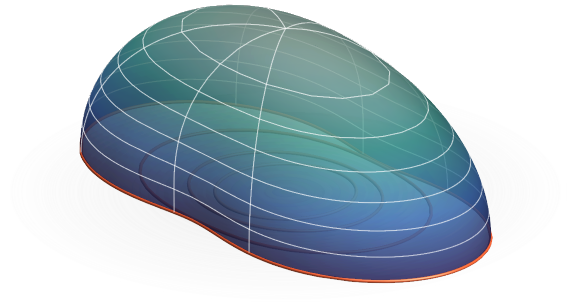}
			\caption{}
			\label{subfig:w_1}
		\end{subfigure}
		\begin{subfigure}{0.47\textwidth}
			\centering
			\includegraphics[width=\textwidth]{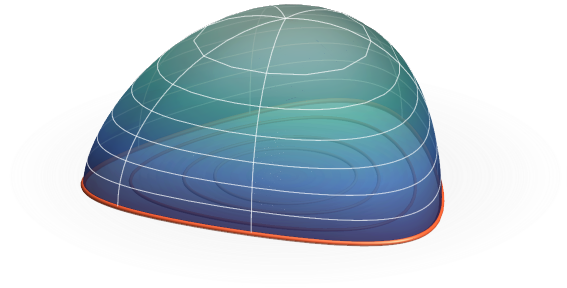}
			\caption{}
			\label{subfig:h_2}
		\end{subfigure}
		\hfill
		\begin{subfigure}{0.47\textwidth}
			\centering
			\includegraphics[width=\textwidth]{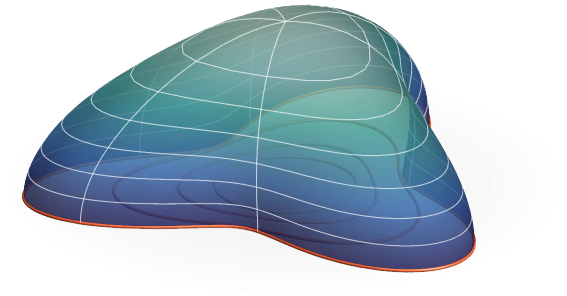}
			\caption{}
			\label{subfig:w_2}
		\end{subfigure}
		\caption{Minimal surfaces for hypocycloidal (\ref{subfig:h_1},\ref{subfig:h_2}) and wavy (\ref{subfig:w_1}, \ref{subfig:w_2}) boundary contours with 
			$n=2$ and $n=3$. The minimal surfaces correspond to $\epsilon = 0.3$.}
		\label{fig:surfaces}
	\end{figure}

	% =============== Minimal surfaces -- plots========== ok =======
	Having obtained the solutions $\rho(y,\theta)$, one can reconstruct the minimal surfaces in EAdS$_3$. Figure~\ref{fig:surfaces} shows the surfaces obtained from hypocycloidal and wavy deformations with $n=2$ and $n=3$ for $\epsilon = 0.3$. In all cases, the level curves at $Z = \mathrm{const}$ become progressively less deformed as they move away from the boundary into the bulk. For the ellipse, this corresponds to the decrease of the effective eccentricity observed in~\cite{Azevedo:2025jra}.
	
	% ==========================================
	
	\section{Discussion and conclusions}
	\label{Sec:Discussion}
	
	% =========== Summary of the method and main results ==========
	This work has examined the vacuum expectation value of the Maldacena--Wilson loop in planar $\mathcal{N}=4$ super Yang--Mills theory for the class of $\mathbb{Z}_n$-invariant deformations of the $1/2$-BPS circle described by the polar parametrization~\eqref{eq:N_mode_rho_y_equal_0}. The leading contribution in each regime, namely the one-loop term at weak coupling and the minimal-area term at strong coupling, was obtained through $\mathcal{O}(\epsilon^4)$ for arbitrary $n$. At strong coupling, the algorithm is not restricted to a given order in $\epsilon$ at fixed $n$, as illustrated by the results in Tables~\ref{tab:hypocycloid_areas} and~\ref{tab:symmetric_wavy_areas}. In practice, the achievable order is limited by computational resources.  
	
	At strong coupling, the rational ansatz~\eqref{eq:Solution_form_general} for the perturbative embedding reduces the minimal-surface equation, order by order in $\epsilon$, to a finite linear algebraic system. Two families of contours---the hypocycloidal and the wavy deformations of the circle---illustrate the method.
	
	% ============ General result ==================================
	% \eqref{eq:B(lambda)_exact} \eqref{eq:lnW_weak} and \eqref{eq:lnW_strong}
	In terms of the Bremsstrahlung function~\eqref{eq:B(lambda)_exact}, the weak-coupling~\eqref{eq:lnW_weak}  and strong-coupling~\eqref{eq:lnW_strong} results combine into the single expression  
	\begin{equation}
		\label{eq:lnW_universal}
		\begin{aligned}
			\ln\frac{\langle\mathcal{W}(\mathcal{C})\rangle}{\langle\mathcal{W}(\mathrm{circle})\rangle}
			&\simeq \pi^2 B(\lambda)\,\Big\{ \epsilon^2\, n(n^2-1)\, d_{1,1}^2
			- 2\epsilon^3\, n(n^2-1)\, d_{1,1}\big(d_{1,0}d_{1,1} - d_{2,1}\big) \\
			&\quad + \epsilon^4\Big[ n(n^2-1)\big(3d_{1,0}^2 d_{1,1}^2 + d_{2,1}^2 - 4d_{1,0}d_{1,1}d_{2,1} + 2d_{1,1}d_{3,1} - 2d_{1,1}^2 d_{2,0}\big) \\
			&\qquad + 2n(4n^2-1)\, d_{2,2}^2 - n(5n^2-2)\, d_{1,1}^2 d_{2,2} + \kappa_n\, d_{1,1}^4 \Big] \Big\} + \mathcal{O}(\epsilon^5),
		\end{aligned}
	\end{equation}
	where $\simeq$ denotes equality at leading order in each regime, i.e. $\mathcal{O}(\lambda)$ at weak coupling and $\mathcal{O}(\sqrt{\lambda})$ at strong coupling, and
	\begin{equation}
		\label{eq:kappa_n}
		\kappa_n =
		\begin{cases}
			-\dfrac{n(7n^4 - 28n^2 + 12)}{24}, & \lambda \ll 1,\\[2ex]
			-\dfrac{n(23n^6 - 86n^4 + 55n^2 - 10)}{16(4n^2-1)}, & \lambda \gg 1.
		\end{cases}
	\end{equation}

	% =========== Universal structure and the Bremsstrahlung function ==========
	In~\eqref{eq:lnW_universal}, the coefficient of $\epsilon^k$ is a sum of monomials of degrees two up to $k$ in the coefficients $d_{k,p}$. This structure follows from expanding $\delta\rho=\rho-1$ in powers of $\epsilon$. The factor $B(\lambda)$ in the degree-two monomials is expected, as the quadratic correction to $\ln\langle\mathcal{W}\rangle$ is governed by the two-point function of the displacement operator, whose normalization is fixed by $B(\lambda)$~\cite{Correa:2012at, Cooke:2017qgm}. The degree-three monomials originate from contributions of order $(\delta\rho)^3$. Their coefficients are nevertheless also proportional to $B(\lambda)$ and coincide at weak and strong coupling. This universality is expected from conformal symmetry, which excludes cubic contributions when the deformation is described by the logarithm of the radius~\cite{Cooke:2018obg}; consequently, the degree-three monomials are inherited from the quadratic term.\footnote{In~\cite{Cooke:2018obg}, the contour is written as $e^{i\theta+g(\theta)}$, so that $g=\ln\rho$ for the contours considered here. Since $\ln\rho=\delta\rho-\tfrac12(\delta\rho)^2+\ldots$, the term quadratic in $g$ contains monomials of degree three in the coefficients $d_{k,p}$.} At degree four, $d_{1,1}^4$ is the first monomial to receive a genuinely quartic contribution, which can be related to integrated four-point functions on the circle~\cite{Cooke:2017qgm}. These functions are not determined by $B(\lambda)$ alone, which explains  the difference in $\kappa_n$ between the two regimes.

	% =========== Limitations of the construction ==========
	% - Assumption: unique global maximum z_star on the symmetry axis
	% - Possible n local maxima (Huang:2016atz); which contour properties trigger it, nature of the transition
	% - Technical: polynomial degree growth (deg 34 at n=15, k=4) and rational interpolation in n beyond O(eps^4)
	Several open questions remain regarding the scope of the method developed here. The construction relies on the assumption that the corresponding minimal surface has a unique global maximum of the holographic coordinate $Z = z_\star$. For sufficiently small deformations of the circle, this assumption is well motivated, since the minimal surface is a smooth deformation of the hemispherical solution. However, as illustrated in~\cite{Huang:2016atz}, the minimal surface may develop $n$ local maxima. At present, it is not clear which geometric properties of the boundary contour determine the existence of such solutions, nor how the transition between the single-maximum and multi-maximum configurations occurs. If the multi-maximum surface is continuously connected to the hemisphere, the transition only reflects the breakdown of the parametrization~\eqref{eq:General_parametrization} and leaves the regularized area, and hence $\ln\langle\mathcal W\rangle$, unaffected. If, instead, a distinct minimal surface acquires a smaller area, the dominant saddle changes and the strong-coupling expectation value undergoes a transition analogous to the Gross--Ooguri transition~\cite{Gross:1998gk, Zarembo:1999bu}, which becomes sharp only at infinite 't Hooft coupling. 
	
	% =========== Beyond the leading order ==========
	The expression~\eqref{eq:lnW_universal} retains only the leading term in each regime. Since $B(\lambda)$ is known exactly~\eqref{eq:B(lambda)_exact}, the coefficients fixed by $B(\lambda)$ also predict the subleading corrections for these contours. These predictions provide a test of two-loop computations~\cite{Cooke:2018obg} and of the one-loop fluctuations of the string around the minimal surface~\cite{Faraggi:2016ekd, Forini:2017whz, Cagnazzo:2017sny, Medina-Rincon:2018wjs} beyond the circular contour.

	% ======== Next works ==================
	%   1 - Limaçon - noncentred contours with reflection symmetry
	%   2 - Symmetric contour with $n$ maximum. 
	A second direction is the case $n=1$, which includes contours with only reflection symmetry, such as the limaçon. These configurations are more subtle because the location of the maximum $z_\star$ is not fixed by symmetry, unlike the $\mathbb Z_{n>1}$-symmetric cases studied here. We hope to address these questions in future work, currently in progress.

	%====================================================================
	\section*{Acknowledgments}

	The work of the author A.B-B is partially funded by  Coordena\c{c}\~ao de Aperfei\c{c}oamento do Pessoal de N\'ivel Superior (CAPES, Brazil), Finance Code 001. The work of the author L.M.P has financial support from Conselho Nacional de Desenvolvimento Cientifico e Tecnologico (CNPq) under grant No. 140963/2023-5 and in part by the Coordenação de Aperfeiçoamento de Pessoal de Nível
	Superior - Brasil (CAPES) - Finance Code 001.
	%====================================================================

	\appendix
	
	\section{Integrals of the one-loop in the weak coupling computation}
	\label{app:Integrals}
	
	This appendix evaluates the integrals~\eqref{eq:Master_integrals}  that enter the one-loop coefficients $\mathcal W_1^{(k)}$ of Section~\ref{sec:Weak}. Let us define $\alpha = -\ell + 2 \eta$, with $\ell \in \mathbb Z$. The power of the sine is defined as
	\begin{equation}
		\label{eq:parity}
		\sin^\alpha u \equiv (\sin u)^{-\ell} (\sin^2 u)^\eta.
	\end{equation}
	So, the integer part carries the sign and the regulator acts on a non-negative function. Under $u \rightarrow - u$, $\sin^\alpha u \rightarrow \sigma_\ell \sin^\alpha u$, with $\sigma_\ell \equiv (-1)^\ell$.  All results are derived for values of  $\alpha$ where the integrals converge, and are extended to $\alpha = - \ell + 2 \eta$ by analytic continuation. 
	
	\subsection*{Generating function}
	For real $m$, consider 	
	\begin{align}
		\mathcal G_\alpha (m)\equiv \int_0^\pi \dd u \sin^\alpha u \, e^{i m u} = e^{i \pi m /2} \mathcal{R}_\alpha (m), \qquad \mathcal R_\alpha (m) = \frac{\pi \Gamma(1 + \alpha)}{2^\alpha \Gamma\left(1 + \frac{\alpha - m}{2}\right)\Gamma\left(1 + \frac{\alpha  + m}{2}\right)}.
	\end{align}
	
	The integral can be evaluated taking $u = \pi/2 + t$ and considering that $\cos^\alpha t$ is even. The integral is a standard result~\cite{Gradshteyn:1943cpj}. This representation shows that $\mathcal R_\alpha (m)$ is real and even in $m$. Therefore, 
	\begin{align}
		\label{eq:G_conjugation}
		\mathcal G_\alpha(-m) = \mathcal G_\alpha^*( m).
	\end{align}
	
	Since $\partial_m \ln \mathcal R _\alpha(m) = - \frac{1}{2}\Delta H_\alpha(m)$, with
	\begin{equation}
		\Delta H_{\alpha}(m) = H_{\frac{\alpha  + m }{2}} - H_{\frac{\alpha -m}{2}}, \qquad H_x = \psi(x +1) + \gamma_{\mathrm{E}},
	\end{equation}
	where $\psi$ is the digamma function, the first moment of the same integrand reads
	\begin{align}
		\label{eq:First_moment}
		\mathcal F _ \alpha (m) \equiv \int_0^\pi \dd u \, u \sin^\alpha u \, e^{i m u } = - i \partial_m \mathcal G_\alpha(m) = \frac 12 \mathcal G_\alpha (m) (\pi + i \Delta H_\alpha (m)).
	\end{align}

	\subsection*{Integral \texorpdfstring{$\mathcal I_\alpha$}{Ia}}
	
	Since $\mathcal I_\alpha$ in~\eqref{eq:Master_integrals} does not depend on $v$, the $v$-integration gives the factor $2\pi - 2 |u|$, and folding $u \in (-\pi, 0)$ onto ($0, \pi$) with~\eqref{eq:parity} yields
	\begin{align}
		\mathcal I _\alpha  = (1 + \sigma_\ell)\int_0^\pi \dd u \,(2\pi - 2u) \sin^\alpha u  = (1 + \sigma_\ell)[2\pi \mathcal G_\alpha (0)- 2 \mathcal F_\alpha (0)].
	\end{align}
	The integral therefore vanishes identically for odd $\ell$. Since $\Delta H_\alpha(0) =0$, the first moment integral~\eqref{eq:First_moment} gives $\mathcal F_\alpha(0) = \frac{\pi}{2}\mathcal R_\alpha(0)$.  Using $\Gamma(1+ \alpha) = \pi^{-1/2}2^\alpha \Gamma\left(\frac{1 + \alpha}{2}\right)\Gamma \left(1 + \frac \alpha 2\right)$ we obtain
	\begin{align}
		\label{eq:I_integral}
		\mathcal I_\alpha = (1+\sigma_\ell)\frac{\pi^{3/2} \Gamma\left(\frac{1+ \alpha}{2}\right)}{\Gamma\left(1 + \frac \alpha 2\right)}
	\end{align}
	
	For even $\ell = - 2 j$, $\alpha = 2 j  + 2\eta$ and the expansion in the regulator reads
	\begin{equation}
		\label{eq:I_expansion}
		\mathcal{I}_{2j+2\eta}=
		\begin{cases}
			\dfrac{2\pi^{3/2}\,\Gamma\big(\frac{1}{2}+j\big)}{\Gamma(1+j)}+\mathcal{O}(\eta), & j\geq0,\\[2ex]
			(-1)^{j+1}\,(-j-1)!\;2\pi^{3/2}\,\Gamma\big(\tfrac{1}{2}+j\big)\,\eta+\mathcal{O}(\eta^2), & j\leq-1.
		\end{cases}
	\end{equation}
	In particular, $\mathcal I _{2\eta} = 2\pi^2 + \mathcal O (\eta)$, which reproduces $\mathcal W_1^{(0)} = \frac{1}{8}$ in~\eqref{eq:W_1-0} and $\mathcal I_{-2  + 2 \eta} =  - 4 \pi^2 \eta + \mathcal{O}(\eta^2)$.

	% ====================================================================
	\subsection*{Mixed integrals.} The integrals $\mathcal{J}_\alpha$ and $\mathcal{K}_\alpha$ of~\eqref{eq:Master_integrals} are the imaginary and real parts of
	\begin{equation}
		\mathcal{E}_\alpha(m_1,m_2)\equiv\mathcal{K}_\alpha(m_1,m_2)+i\,\mathcal{J}_\alpha(m_1,m_2)
		=\int_{-\pi}^{\pi}\dd u\int_{|u|}^{2\pi-|u|}\dd v\,\sin^\alpha u\;e^{i(m_1u+m_2v)}.
	\end{equation}
	For $m_2\in\mathbb{Z}$, the $v$-integration gives a real and even function of $u$,
	\begin{equation}
		w_{m_2}(u)\equiv\int_{|u|}^{2\pi-|u|}\dd v\,e^{im_2v}=
		\begin{cases}
			2\pi-2|u|, & m_2=0,\\[1ex]
			-\dfrac{2}{m_2}\sin\big(m_2|u|\big), & m_2\neq0,
		\end{cases}
	\end{equation}
	and folding the interval $u\in(-\pi,0)$ onto $(0,\pi)$ with~\eqref{eq:parity} yields
	\begin{equation}
		\label{eq:E_folded}
		\mathcal{E}_\alpha(m_1,m_2)=\int_0^\pi\dd u\,\sin^\alpha u\;w_{m_2}(u)\,\big(e^{im_1u}+\sigma_\ell\,e^{-im_1u}\big).
	\end{equation}
	For even $\ell$ the bracket equals $2\cos(m_1u)$ and $\mathcal{J}_\alpha$ vanishes, whereas for odd $\ell$ it equals $2i\sin(m_1u)$ and $\mathcal{K}_\alpha$ vanishes. Writing $\sin(m_2u)$ in exponentials and using~\eqref{eq:G_conjugation} for $m_2\neq0$, and~\eqref{eq:First_moment} for $m_2=0$, gives
	\begin{equation}
		\label{eq:E_result}
		\mathcal{E}_\alpha(m_1,m_2)=
		\begin{cases}
			\pi\,\tilde{\mathsf{Q}}_\ell\,\mathcal{G}_\alpha(m_1)-i\,\Delta H_\alpha(m_1)\,\tilde{\mathsf{P}}_\ell\,\mathcal{G}_\alpha(m_1), & m_2=0,\\[1.2ex]
			\dfrac{i}{m_2}\Big[\tilde{\mathsf{P}}_\ell\,\mathcal{G}_\alpha(m_1+m_2)-\tilde{\mathsf{P}}_\ell\,\mathcal{G}_\alpha(m_1-m_2)\Big], & m_2\neq0,
		\end{cases}
	\end{equation}
	with $\tilde{\mathsf{P}}_\ell z\equiv z-\sigma_\ell z^*$ and $\tilde{\mathsf{Q}}_\ell z\equiv z+\sigma_\ell z^*$. In terms of $\mathcal{R}_\alpha$ and $\Delta_\pm\equiv m_1\pm m_2$, the nonvanishing components for even $\ell$ are
	\begin{subequations}
		\label{eq:K_result}
		\begin{align}
			\mathcal{K}_\alpha(m_1,0)&=2\,\mathcal{R}_\alpha(m_1)\Big[\pi\cos\tfrac{\pi m_1}{2}+\Delta H_\alpha(m_1)\sin\tfrac{\pi m_1}{2}\Big],\\
			\mathcal{K}_\alpha(m_1,m_2)&=\frac{2}{m_2}\Big[\mathcal{R}_\alpha(\Delta_-)\sin\tfrac{\pi\Delta_-}{2}-\mathcal{R}_\alpha(\Delta_+)\sin\tfrac{\pi\Delta_+}{2}\Big],\qquad m_2\neq0.
		\end{align}
	\end{subequations}
	For odd $\ell$ we have,
	\begin{subequations}
		\label{eq:J_result}
		\begin{align}
			\mathcal{J}_\alpha(m_1,0)&=2\,\mathcal{R}_\alpha(m_1)\Big[\pi\sin\tfrac{\pi m_1}{2}-\Delta H_\alpha(m_1)\cos\tfrac{\pi m_1}{2}\Big],\\
			\mathcal{J}_\alpha(m_1,m_2)&=\frac{2}{m_2}\Big[\mathcal{R}_\alpha(\Delta_+)\cos\tfrac{\pi\Delta_+}{2}-\mathcal{R}_\alpha(\Delta_-)\cos\tfrac{\pi\Delta_-}{2}\Big],\qquad m_2\neq0.
		\end{align}
	\end{subequations}

	% =============================================
	% =============================================
	\section{Explicit construction of the algebraic system: the elliptical contour}
	\label{app:Algebric_system}
	
	This appendix constructs the algebraic system~\eqref{eq:Algebraic_system} explicitly for the elliptical contour~\eqref{eq:Ellipse_para} at order $\epsilon^2$, the lowest order with nonvanishing source terms. The differential equations and their solutions at this order were obtained by direct integration in~\cite{Azevedo:2025jra}, which provides an independent check of every step.
	
	%Conventions.
	The expansion of~\cite{Azevedo:2025jra} is organized in powers of the eccentricity $ \varepsilon\equiv\epsilon_{\mathrm{ecc}}$, whereas the present one uses $\epsilon=\epsilon_{\mathrm{ecc}}^2$ and $n=2$. The order $\epsilon_{\mathrm{ecc}}^{2k}$ of that reference therefore corresponds to the order $\epsilon^k$ here, and its harmonic $\cos(2p\theta)$ to the mode $p$. Denoting by a superscript ``ell'' the quantities of~\cite{Azevedo:2025jra}, the dictionary reads
	\begin{equation}
		\label{eq:Ellipse_dictionary}
		\rho^{\mathrm{ell}}_{2k,2p}\to\rho_{k,p},\qquad z^{\mathrm{ell}}_{2k}\to z_k,\qquad F^{\mathrm{ell}}\to H,\qquad H^{\mathrm{ell}}_{2k,0}\to S_{k,0},\qquad \zeta^{\mathrm{ell}}_{2k,2p}\to S_{k,p}\quad(p\ge1).
	\end{equation}
	The boundary data follow from~\eqref{eq:Ellipse_para},
	\begin{equation}
		\label{eq:Ellipse_d}
		d_{1,0}=-\frac14,\qquad d_{1,1}=\frac14,\qquad d_{2,0}=-\frac{7}{64},\qquad d_{2,1}=\frac{1}{16},\qquad d_{2,2}=\frac{3}{64}.
	\end{equation}
	
	%First order.
	Since $S_1=0$, the solution at order $\epsilon$ is given by the homogeneous expressions~\eqref{eq:Homogeneous_solutions} with $n=2$,
	\begin{equation}
		\label{eq:Ellipse_first_order}
		\rho_{1,0}(y)=-\frac{1}{4}\sqrt{1-y^2},\qquad \rho_{1,1}(y)=\frac{1}{4}\,\frac{(1+2y)\sqrt{1-y^2}}{(1+y)^2},\qquad z_1=-\frac14 ,
	\end{equation}
	where $\rho_{1,1}$ has the form~\eqref{eq:Normalization_of_m} with $m_{2,1}=2$.
	
	%Polynomial structure.
	Equation~\eqref{eq:M_nk} gives $m_{2,2}=4$, in agreement with the recursion~\eqref{eq:Recursive_relation}, $m_{2,2}-m_{2,1}=\lfloor 2/2\rfloor+1+(2\bmod 2)=2$. Since $np=2p$ is even for every $p$, all modes share $s=1/2$ and the same prefactor
	\begin{equation}
		\Phi(y)=\frac{\sqrt{1-y^2}}{(1+y)^4}.
	\end{equation}
	The ansatz~\eqref{eq:Solution_form_general} and the source structure~\eqref{eq:Source_term_expression_general} then take the form
	\begin{equation}
		\begin{aligned}
			\label{eq:Ellipse_ansatz}
			\rho_{2,0}(y)&=\Phi(y)\,P^{(0)}_4(y),\qquad \rho_{2,p}=\Phi(y)\,P^{(p)}_3(y)\quad(p=1,2),\\
			S_{2,p}(y)&=\Phi(y)\,Q^{(p)}_4(y)\quad(p=0,1,2),
		\end{aligned}
	\end{equation}
	with $P^{(p)}(y)=\sum_i a^{(p)}_i y^i$ and $Q^{(p)}(y)=\sum_i b^{(p)}_i y^i$, where the fixed indices $(n,k)=(2,2)$ are suppressed. The power of $(1+y)$ agrees with the estimate~\eqref{eq:Source_term_structure}. Indeed, $\rho_{1,1}\propto(1-y)^{1/2}(1+y)^{-3/2}(1+2y)$ implies that $\partial_y^2\rho_{1,1}$ equals $(1-y)^{-3/2}(1+y)^{-7/2}$ times a polynomial, so that $y(1-y^2)^{3/2}\rho_{1,1}\partial_y^2\rho_{1,1}$ is proportional to $\Phi(y)$ times a polynomial.
	
	%Source terms.
	Substituting~\eqref{eq:Ellipse_first_order} into~\eqref{eq:Differential_equation_rho_y}, collecting the $\mathcal{O}(\epsilon^2)$ terms in the form~\eqref{eq:General perturbative equation k} and projecting onto $\cos(2p\theta)$ gives
	\begin{subequations}
		\label{eq:Ellipse_sources}
		\begin{align}
			Q^{(0)}(y) &=-\frac{3}{32}y - \frac{3}{8} y^2 - \frac{15}{32}y^3 + \frac{21}{8}y^4,\\
			Q^{(1)}(y) &= 0,\\
			Q^{(2)}(y) &= - \frac{11}{32}y -\frac{11}{8}y^2 - \frac{95}{32}y^3 - \frac{3}{8}y^4,
		\end{align}
	\end{subequations}
	which coincide with $H^{\mathrm{ell}}_{4,0}$ and $\zeta^{\mathrm{ell}}_{4,4}$ of~\cite{Azevedo:2025jra}, together with the vanishing source of $\rho^{\mathrm{ell}}_{4,2}$. The source coefficients are therefore
	\begin{equation}
		\label{eq:Ellipse_b}
		\begin{aligned}
			\big(b^{(0)}_0,\ldots,b^{(0)}_4\big) &= \Big(0,\,-\tfrac{3}{32},\,-\tfrac{3}{8},\,-\tfrac{15}{32},\,\tfrac{21}{8}\Big),\\
			\big(b^{(1)}_0,\ldots,b^{(1)}_4\big) &= (0,\,0,\,0,\,0,\,0),\\
			\big(b^{(2)}_0,\ldots,b^{(2)}_4\big) &= \Big(0,\,-\tfrac{11}{32},\,-\tfrac{11}{8},\,-\tfrac{95}{32},\,-\tfrac{3}{8}\Big).
		\end{aligned}
	\end{equation}
	%

	%Boundary conditions.
	Since $\Phi(0)=1$, the Dirichlet condition~\eqref{eq:Boundary_conditions} at $y=0$ reduces to $a^{(p)}_0=d_{2,p}$. The condition $\rho_{2,p}(1)=0$ is satisfied identically by the factor $\sqrt{1-y^2}$ in $\Phi$. For $p=0$, the term proportional to $z_2$ in~\eqref{eq:Master_poly_equations} raises the degree of the right-hand side to 7, while $Q^{(0)}$ has degree 4. The coefficients of $y^5$, $y^6$ and $y^7$ on the right-hand side are $14(a^{(0)}_4-z_2)$, $8(a^{(0)}_4-z_2)$ and $2(a^{(0)}_4-z_2)$, and all three vanish for
	\begin{equation}
		z_2=a^{(0)}_4 .
	\end{equation}
	
	%Matrix of the system.
	For $m=4$ and $s=1/2$, the constants of~\eqref{eq:Master_poly_equations} are $M_0=14-4p^2$ and $M_1=6$, and the polynomials are
	\begin{equation}
		\mathcal{I}_0=8+(14-4p^2)\,y-24y^2+6y^3,\qquad \mathcal{I}_1=-2-8y+6y^2+8y^3-4y^4,\qquad \mathcal{I}_2=y(1-y^2)^2 .
	\end{equation}
	Collecting the coefficients of $y^0,\ldots,y^4$, with $z_2=a^{(0)}_4$ for $p=0$, and appending the boundary condition as the last row, the system~\eqref{eq:Algebraic_system} $\boldsymbol{b}^{(p)}=\boldsymbol{\Gamma}^{(p)}\cdot\boldsymbol{a}^{(p)}$, with $\boldsymbol{b}^{(p)}=(b^{(p)}_0,\ldots,b^{(p)}_4,d_{2,p})$, is determined by
	{\small
		\begin{equation}
			\label{eq:Ellipse_Gamma}
			\boldsymbol{\Gamma}^{(0)}=\begin{pmatrix}
				8 & -2 & 0 & 0 & 0\\
				14 & 0 & -2 & 0 & -2\\
				-24 & 20 & -8 & 0 & -8\\
				6 & -16 & 22 & -16 & -10\\
				0 & 2 & -8 & 20 & -40\\
				1 & 0 & 0 & 0 & 0
			\end{pmatrix},\quad
			\boldsymbol{\Gamma}^{(1)}=\begin{pmatrix}
				8 & -2 & 0 & 0\\
				10 & 0 & -2 & 0\\
				-24 & 16 & -8 & 0\\
				6 & -16 & 18 & -16\\
				0 & 2 & -8 & 16\\
				1 & 0 & 0 & 0
			\end{pmatrix},\quad
			\boldsymbol{\Gamma}^{(2)}=\begin{pmatrix}
				8 & -2 & 0 & 0\\
				-2 & 0 & -2 & 0\\
				-24 & 4 & -8 & 0\\
				6 & -16 & 6 & -16\\
				0 & 2 & -8 & 4\\
				1 & 0 & 0 & 0
			\end{pmatrix}.
	\end{equation}}
	
	\noindent These matrices follow from the general entries~\eqref{eq:Gamma_matrix}. The three modes differ only in the subdiagonal $\Gamma_{i,i-1}$, which carries $M_0$  and, for $p=0$, in the additional column of $a^{(0)}_4$, which carries the contribution of $z_2$. In every case the system has six equations, while the unknowns are five for $p=0$ and four for $p=1,2$, in agreement with~\eqref{eq:N_eq-N_unk}.
	
	%Solvability conditions.
	In reduced row-echelon form, the left null spaces are spanned by
	\begin{equation}
		\label{eq:Ellipse_kernels}
		\begin{aligned}
			\ker\boldsymbol{\Gamma}^{(0)T} &= \mathrm{span}\Big\{\big(1,\,-\tfrac{2}{5},\,\tfrac{1}{10},\,0,\,0,\,0\big)\Big\},\\
			\ker\boldsymbol{\Gamma}^{(1)T} &= \mathrm{span}\Big\{\big(1,\,0,\,\tfrac{5}{12},\,\tfrac{1}{3},\,\tfrac{1}{3},\,0\big),\,\big(0,\,1,\,\tfrac{7}{12},\,\tfrac{2}{3},\,\tfrac{2}{3},\,0\big)\Big\},\\
			\ker\boldsymbol{\Gamma}^{(2)T} &= \mathrm{span}\Big\{\big(1,\,0,\,\tfrac{13}{42},\,-\tfrac{2}{21},\,-\tfrac{8}{21},\,0\big),\,\big(0,\,1,\,-\tfrac{2}{21},\,-\tfrac{1}{21},\,-\tfrac{4}{21},\,0\big)\Big\}.
		\end{aligned}
	\end{equation}
	The last component of every null vector vanishes, so the conditions $\boldsymbol{b}^{(p)}\perp\ker\boldsymbol{\Gamma}^{(p)T}$ constrain the source coefficients alone and are independent of the boundary data. Each basis vector fixes one of the coefficients $b_0$ and $b_1$ in terms of the remaining ones, which gives the constraints~\eqref{eq:b_0_and_b_1_constraint} in explicit form,
	\begin{subequations}
		\label{eq:Ellipse_constraints}
		\begin{align}
			p=0:&\quad b_0=\tfrac{2}{5}b_1-\tfrac{1}{10}b_2,\\
			p=1:&\quad b_0=-\tfrac{5}{12}b_2-\tfrac{1}{3}b_3-\tfrac{1}{3}b_4,\qquad b_1=-\tfrac{7}{12}b_2-\tfrac{2}{3}b_3-\tfrac{2}{3}b_4,\\
			p=2:&\quad b_0=-\tfrac{13}{42}b_2+\tfrac{2}{21}b_3+\tfrac{8}{21}b_4,\qquad b_1=\tfrac{2}{21}b_2+\tfrac{1}{21}b_3+\tfrac{4}{21}b_4,
		\end{align}
	\end{subequations}
	where the superscript $(p)$ is omitted. The coefficients~\eqref{eq:Ellipse_b} satisfy these relations with $b_0=0$. For $p=0$, the condition reduces to $b_2=4b_1$. For $p=2$, the two conditions become $13\,b_2=4\,b_3+16\,b_4$ and $21\,b_1=2\,b_2+b_3+4\,b_4$. Both conditions for $p=1$ hold trivially.
	
	%Reduced systems and solution.
	Removing the row of $b_0$ for $p=0$ and the rows of $b_0$ and $b_1$ for $p=1,2$ leaves the square systems
	\begin{equation}
		\begin{pmatrix} b^{(0)}_1\\ b^{(0)}_2\\ b^{(0)}_3\\ b^{(0)}_4\\ d_{2,0}\end{pmatrix}
		=\begin{pmatrix}
			14 & 0 & -2 & 0 & -2\\
			-24 & 20 & -8 & 0 & -8\\
			6 & -16 & 22 & -16 & -10\\
			0 & 2 & -8 & 20 & -40\\
			1 & 0 & 0 & 0 & 0
		\end{pmatrix}\boldsymbol{a}^{(0)},\quad
		\begin{pmatrix} b^{(p)}_2\\ b^{(p)}_3\\ b^{(p)}_4\\ d_{2,p}\end{pmatrix}
		=\begin{pmatrix}
			-24 & 6+M_0 & -8 & 0\\
			6 & -16 & 8+M_0 & -16\\
			0 & 2 & -8 & 6+M_0\\
			1 & 0 & 0 & 0
		\end{pmatrix}\boldsymbol{a}^{(p)},
	\end{equation}
	with $M_0=10$ for $p=1$ and $M_0=-2$ for $p=2$. The data~\eqref{eq:Ellipse_d} and~\eqref{eq:Ellipse_b} give
	\begin{equation}
		\begin{aligned}
			\boldsymbol{a}^{(0)} &= \Big(-\tfrac{7}{64},\,-\tfrac{7}{16},\,-\tfrac{19}{32},\,-\tfrac{5}{16},\,-\tfrac{1}{8}\Big),\\
			\boldsymbol{a}^{(1)} &= \Big(\tfrac{1}{16},\,\tfrac{1}{4},\,\tfrac{5}{16},\,\tfrac{1}{8}\Big),\\
			\boldsymbol{a}^{(2)} &= \Big(\tfrac{3}{64},\,\tfrac{3}{16},\,\tfrac{1}{8},\,\tfrac{1}{16}\Big).
		\end{aligned}
	\end{equation}
	The corresponding embedding functions are
	\begin{subequations}
		\label{eq:Ellipse_rho2}
		\begin{align}
			\rho_{2,0}(y) &= -\frac{\sqrt{1-y^2}\,\big(7+28y+38y^2+20y^3+8y^4\big)}{64\,(1+y)^4},\\
			\rho_{2,1}(y) &= \frac{\sqrt{1-y^2}\,(1+2y)}{16\,(1+y)^2},\\
			\rho_{2,2}(y) &= \frac{\sqrt{1-y^2}\,\big(3+12y+8y^2+4y^3\big)}{64\,(1+y)^4},
		\end{align}
	\end{subequations}
	together with $z_2=-\tfrac18$. Under the dictionary~\eqref{eq:Ellipse_dictionary}, these coincide with the solutions $\rho^{\mathrm{ell}}_{4,0}$, $\rho^{\mathrm{ell}}_{4,2}$, $\rho^{\mathrm{ell}}_{4,4}$ and with $z^{\mathrm{ell}}_4=-\tfrac18$ of~\cite{Azevedo:2025jra}. Since $S_{2,1}=0$, the mode $\rho_{2,1}$ is the homogeneous solution~\eqref{eq:Rho_kp_homogeneous} with $d_{2,1}$, and the factor $(1+y)^2$ of $P^{(1)}(y)=(1+2y)(1+y)^2/16$ only compensates for the common denominator $(1+y)^{m_{2,2}}$. The value of $z_2$ also agrees with the general expansion of $z_\star^{(n)}$, $z_2=d_{2,0}-\tfrac14 d_{1,1}^2=-\tfrac{1}{8}$, and the $\mathcal{O}(\epsilon^2)$ term of $\tilde A^{(n=2)}$, $-3\pi d_{1,1}^2\epsilon^2=-\tfrac{3\pi}{16}\epsilon_{\mathrm{ecc}}^4$, reproduces the leading correction to the regularized area found in~\cite{Azevedo:2025jra}.
	
	\bibliographystyle{utphys}

	\bibliography{Contours}

\end{document}